\providecommand{\classoptions}{journal}
\documentclass[\classoptions]{IEEEtran}
\usepackage{amsmath,amssymb,amsthm}
\usepackage{cite}
\usepackage{graphicx}
\usepackage{booktabs}
\usepackage{adjustbox}
\newif\ifonecol
\ifdefined\onecolreview\onecoltrue\fi
\usepackage{pgfplots}
\pgfplotsset{compat=1.18}
\usepackage[hidelinks]{hyperref}

\newtheorem{theorem}{Theorem}
\newtheorem{lemma}{Lemma}
\newtheorem{proposition}{Proposition}
\newtheorem{corollary}{Corollary}
\theoremstyle{remark}

\newcommand{\E}{\mathbb E}
\newcommand{\R}{\mathbb R}
\newcommand{\C}{\mathbb C}
\newcommand{\Pc}{\mathcal P}
\newcommand{\He}{\mathrm{He}}
\newcommand{\Zb}{\mathcal Z}
\newcommand{\Kr}{\mathcal K}

\begin{document}

\title{The Capacity-Achieving Input of Peak-Limited\\Gaussian Channels: Certified Transition Maps\\
and Second-Order Transitions}

\author{Alessandro~Ugolini%
\thanks{A.~Ugolini is with the Department of Engineering and Architecture, University of Parma, and CNIT
Research Unit, Parma, Italy (e-mail: alessandro.ugolini@unipr.it).}}

\maketitle

\noindent\fbox{\parbox{\dimexpr\columnwidth-2\fboxsep-2\fboxrule\relax}{\small
\textbf{How to cite.} This paper has been submitted to the IEEE Transactions on Information Theory. Please cite it as:
A.~Ugolini, ``The capacity-achieving input of peak-limited Gaussian channels: Certified transition maps and
second-order transitions,'' submitted to \emph{IEEE Trans. Inform. Theory}, 2026.}}
\vspace{1ex}

\begin{abstract}
We consider the scalar and quadrature Gaussian channels with a peak constraint, whose capacity-achieving inputs
consist of finitely many mass points and rings, respectively, and study how the optimal input changes with the peak
amplitude. Through the total positivity of the noncentral chi-square kernel, we show that the support can change only
at the origin, previously known only for the scalar channel. The mutual information has a negative definite Hessian in the
radii and masses of the optimal input, which are therefore real-analytic between transitions. The capacity
is continuously differentiable, with derivative equal to the minimum mean-square error of the optimal input divided
by the peak amplitude. Every scalar transition and every certified one is forward transversal, and at such a transition a
new mass at the origin grows linearly, or a new pair or ring opens as the square root of the distance from the
transition, and the second derivative of the capacity jumps upward. With a validated
continuation in ball arithmetic, we certify the optimal input on whole amplitude ranges, through the sixth transition of the
scalar channel, at $A\approx6.979$, and the fifth of the quadrature channel, at a peak signal-to-noise ratio of
$13.53$~dB, with these eleven transitions, six of them not known rigorously
before, and their normal-form constants. We certify the capacity and the support at $71$ and $44$ isolated
amplitudes, up to $22$ mass points and $17$ rings, and $29$ further quadrature transitions individually, up to $25.83$~dB.
\end{abstract}


\section{Introduction}

\IEEEPARstart{T}{he} capacity of the additive white Gaussian noise (AWGN) channel with an amplitude (peak)
constraint on the input has been studied since the seminal work of
Smith~\cite{c_smith_1971_amplitude_variance_constrained}, who proved that the capacity-achieving input distribution
(CAID) is discrete, with a finite number of mass points, in contrast with the Gaussian optimal input of the
average-power-constrained channel. For the quadrature channel with a peak constraint, Shamai and
Bar-David~\cite{c_shamai_bardavid_1995_quadrature_peak} showed that the CAID has uniform phase and a modulus with
finitely many support points, so that it consists of finitely many rings, possibly including a mass at the origin.
The same structure has been found for the vector Gaussian channel with inputs in a
ball~\cite{g_dytso_al_poor_shamai_2019_peak_vector_estimation,g_rassouli_clerckx_2016_vector_bounded_inputs,g_dytso_goldenbaum_poor_shamai_2019_ac_mimo_entropy,g_favano_ferrari_magarini_barletta_2021_ac_vector_gaussian},
for optical intensity channels~\cite{o_hranilovic_kschischang_2004_capacity_bounds_oic}, for conditionally Gaussian
channels~\cite{chan_hranilovic_kschischang_2005_conditionally_gaussian} and for several fading
channels~\cite{c_abou_faycal_trott_shamai_2001_rayleigh}. Peak constraints model the saturation of power amplifiers
and of optical sources, and, in the quadrature channel, the rings of the CAID are the information-theoretic
counterpart of the amplitude and phase-shift keying constellations used with saturated amplifiers, which also
discretize the phase of each ring.

For the scalar amplitude-constrained AWGN (AC-AWGN) channel, the binary input on $\{\pm A\}$ is optimal if and only
if $A\le\bar A_1\approx1.6659$, as proved in~\cite{g_dytso_al_poor_shamai_2019_peak_vector_estimation} by
characterizing the threshold as the solution of an integral equation, and, in the quadrature channel, a single ring
is optimal up to a radius that is characterized in the same way. Beyond these thresholds, the number of mass points
$K(A)$ of the scalar channel was long known only through bounds of orders
$A\sqrt{\log A}$~\cite{g_wang_barletta_dytso_2026_improved_lower_bound_cardinality} and
$A^2$~\cite{g_dytso_yagli_poor_shamai_2020_upper_bound_mass_points} and through numerical computations of the
CAID~\cite{huang_meyn_2005_optimal_distributions}. A lower bound of order $A^{4/3}$ has recently been
proved~\cite{g_firdaus_barletta_dytso_2026_four_thirds_lower_bound}, and the exact asymptotic law is
$K(A)\sim\frac32\big(\frac3{16\pi^2}\big)^{1/3}A^{4/3}\approx0.4002\,A^{4/3}$~\cite{g_li_2026_support_asymptotics_heat_flow,g_fan_zou_gao_wang_2026_support_transitions_counting_law}.
In the quadrature channel, the number of rings grows at least linearly with the peak
radius~\cite{g_favano_ferrari_magarini_barletta_2021_ac_vector_gaussian}, and at most quadratically~\cite{g_dytso_yagli_poor_shamai_2020_upper_bound_mass_points}.

The transition amplitudes, i.e., the values of $A$ where the number of mass points changes, were first studied by
Sharma and Shamai~\cite{g_sharma_shamai_2010_transition_points}, who derived necessary and sufficient conditions at
the transitions and computed the first two of them, $1.671$ and $2.786$, under the conjecture that the number of
mass points increases by one at a time, with the new point appearing at the origin. A local analysis of the
evolution of the support~\cite{g_barletta_dytso_2026_evolution_of_support} showed that, under suitable conditions,
new points can only appear at the origin and that the CAID is continuous in the amplitude; the accompanying
floating-point computations~\cite{c_barletta_dytso_2026_awgn_support_transitions_code} place the second transition
at about $2.9075$ instead of $2.786$. Recently, the first three transitions of the scalar channel and the first two
of the quadrature channel have been certified with ball arithmetic, to about ten
digits~\cite{g_liu_xu_xu_2026_certified_support_transitions}, and the conjecture
of~\cite{g_sharma_shamai_2010_transition_points} has been
proved~\cite{g_fan_zou_gao_wang_2026_support_transitions_counting_law}. In the scalar channel, the number of mass
points increases by one at each transition, alternately by the appearance of a point at the origin and by the
splitting of the point at the origin, and the second derivative of the capacity jumps upward at every transition.
The locations of the transitions beyond the first three, however, are known only from floating-point computations.
For the quadrature channel, the transitions beyond the first two are known only numerically, and the analytic results
of~\cite{g_barletta_dytso_2026_evolution_of_support,g_fan_zou_gao_wang_2026_support_transitions_counting_law} do not
apply.

The exact determination of the transitions is not only of theoretical interest. Near a transition, the margins of
the optimality conditions vanish, and numerically computed supports are unreliable there, as the discrepancy on the
second transition shows; a rigorous reference is needed to assess numerical methods. Moreover, the way the CAID
changes at a transition explains why numerically computed capacities are accurate even when the computed support is
not. The problem is also well suited to computer-assisted proofs~\cite{tucker_2011_validated_numerics}, which have
recently been applied to capacity problems such as the binary deletion
channel~\cite{c_pinto_ribeiro_2026_deletion_parallel_ba,c_papailiopoulos_2026_deletion_capacity_certified}. The
Karush-Kuhn-Tucker (KKT) conditions are necessary and sufficient and the CAID is unique, so that a rigorous proof that
a candidate input satisfies them proves that it is the CAID. The difficulty is that they involve integrals of the
logarithm of a Gaussian mixture, which must be enclosed rigorously at every point of the input set and, to cover a
range of amplitudes, at every amplitude in that range. Similar changes of support occur in rate-distortion
theory~\cite{rose_1994_mapping,agmon_2021_critical_slowing,agmon_2024_root_tracking} and in the least favorable prior
for a bounded normal
mean~\cite{c_casella_strawderman_1981_bounded_normal_mean,bickel_1981_minimax_restricted}, whose three-point
conjecture rests on numerical evidence~\cite{gourdin_jaumard_macgibbon_1994_bounded_minimax}.

In this paper, we address both the structure and the rigorous determination of the CAID of the two channels. We
treat them together, as channels with rotation-invariant inputs in dimension $d\in\{1,2\}$. The contributions are
the following.

First, we show that every zero of the KKT function inside the peak constraint, except possibly the origin, is a
nondegenerate support radius, so that the support can change only at the origin. We prove this for both channels with
one argument: we count the zeros of the KKT function, as a function of the squared radius, through the total
positivity of the noncentral chi-square kernel with $d$ degrees of freedom, which we prove also at the end point
that corresponds to the origin.
For the scalar channel, this result was obtained
in~\cite{g_barletta_dytso_2026_evolution_of_support,g_fan_zou_gao_wang_2026_support_transitions_counting_law} with
the Gaussian kernel; for the quadrature channel, it is new.

Second, we show that the Hessian of the mutual information with respect to the radii and masses of the CAID is
negative definite at every amplitude, as the sum of minus a Gram matrix of linearly independent functions and of a
negative semidefinite term given by the KKT conditions, so that the radii and masses are real-analytic between
transitions. We derive the normal forms of the two types of transitions, the appearance of a mass at the origin and
its opening into a symmetric pair or a ring, with constants given by Schur complements and bounded on both sides. The
capacity is continuously differentiable, with derivative equal to the minimum mean-square error (MMSE) of the CAID
divided by the peak amplitude, and its second derivative has an explicit, strictly positive jump at each forward
transversal transition, i.e., one whose transversality derivative is positive, which also gives the rate loss of an input that retains the support
structure of the preceding branch, with its parameters reoptimized along that branch. For the scalar channel, most of these
results are also in~\cite{g_fan_zou_gao_wang_2026_support_transitions_counting_law}, which also proves the
transversality conditions at every transition and states $C\in C^1$, and, at the first three transitions,
in~\cite{g_liu_xu_xu_2026_certified_support_transitions}; we prove them again since one argument covers both
channels. New are the results for the quadrature channel, the two-sided bounds of the constants, and
$C'=\mathrm{mmse}/A$ at every amplitude, the transitions included.

Third, we propose a computer-assisted method that certifies the KKT conditions on whole intervals of amplitudes,
based on ball arithmetic with rigorous integration~\cite{johansson_2017_arb,johansson_2018_integration}, on a
parametric Krawczyk
test~\cite{krawczyk_1969_newton,neumaier_1990_interval_methods,moore_kearfott_cloud_2009_interval}, which gives a
validated continuation of the solution branch of the stationarity
system~\cite{vandenberg_lessard_mischaikow_2010_branch_following}, whose Jacobian is nonsingular by the analysis
above, and on a branch-and-bound check of the KKT inequality along the branch. The transitions are enclosed as the unique roots of
transition functions. A similar method is used in~\cite{g_liu_xu_xu_2026_certified_support_transitions}, where the
KKT inequality is checked on cells in the squared radius; here, it is checked by a branch-and-bound in the scaled
radius, with a mean-value form along the branch. We certify the CAID of the scalar channel on $(0,\bar
A_6]$, with $\bar A_6\approx6.979$, where it has seven mass points, and of the quadrature channel up to $\bar
R_5\approx6.712$, i.e., a peak signal-to-noise ratio (SNR) of $13.53$~dB, where it has three rings, and on short
ranges above both, of widths $4.4\cdot10^{-4}$ in $A$ and $5.1\cdot10^{-3}$ in $R$. The eleven transitions are enclosed to $26$ to $30$ digits, in agreement
with~\cite{g_liu_xu_xu_2026_certified_support_transitions} at the first five. For the scalar channel, this gives an
independent proof on $(0,\bar A_6]$ of the alternation proved
in~\cite{g_fan_zou_gao_wang_2026_support_transitions_counting_law}, together with the locations of the transitions;
in both channels, the last three certified transitions were not known rigorously. The main result is the range, not
the number of digits: the digits come from the final enclosures of the transitions, which need a high precision to
decide the signs of margins that vanish there. The certificates also verify the transversality conditions, and we
enclose the constants of the normal forms to about $20$ digits.

Fourth, at single amplitudes, we certify the capacity to within $10^{-12}$~nats and the number of mass points or
rings at $71$ amplitudes of the scalar channel up to $A=17.99$ and at $44$ values of the SNR of the quadrature channel
up to $25.5$~dB, and we compare the counts with the asymptotic law
of~\cite{g_li_2026_support_asymptotics_heat_flow,g_fan_zou_gao_wang_2026_support_transitions_counting_law}. For the
quadrature channel, we also certify, one by one, the $29$ transitions found numerically beyond $\bar R_5$, up to
$25.83$~dB: at each of them, the CAID, the transition and its transversality condition, which no analytic result
covers, although not the absence of other transitions between them.

The paper is organized as follows. In Section~\ref{sec:model}, we recall the system model and the KKT conditions. In
Section~\ref{sec:theory}, we study how the CAID depends on the amplitude, derive the normal forms of the transitions
and compute the derivatives of the capacity. In Section~\ref{sec:method}, we describe the computer-assisted method.
The certified results are reported in Sections~\ref{sec:results} and~\ref{sec:resultsquad} for the scalar and the
quadrature channel, respectively, the constants of the transitions in Section~\ref{sec:constants}, and the results
beyond the certified ranges in Section~\ref{sec:beyond}. Section~\ref{sec:conclusions} concludes the paper, and the
proofs of Section~\ref{sec:theory} are in Appendix~\ref{app:proofs}.
\section{System Model and Optimality Conditions}\label{sec:model}

We consider the channel $Y=X+Z$, where $X\in\R^d$, $d\in\{1,2\}$, satisfies $|X|\le A$ almost surely, and
$Z\sim\mathcal N(0,\mathbb I_d)$ is independent of $X$. For $d=1$, this is the AC-AWGN channel; for $d=2$, we
identify $\R^2$ with $\C$, and this is the quadrature channel with a peak constraint and unit noise variance per
real dimension, whose peak SNR is $P/N=A^2/2$. We denote by $\Pc_A$ the set of probability measures on the ball
$\{|x|\le A\}$ with the topology of weak convergence, by $\varphi_d$ the density of $Z$, and, for $P\in\Pc_A$, by
$f_P(y)=\int\varphi_d(y-x)\,\mathrm{d}P(x)$ the output density and by $I(P)$ the mutual information. The capacity is
$C(A)=\max_{P\in\Pc_A}I(P)$. All logarithms are natural, so that information is in nats per channel use unless
stated otherwise. We use the information density
\begin{equation}
i(x;P)=-\int\varphi_d(t)\log f_P(x+t)\,\mathrm{d}t-h(Z)\,,
\label{eq:i}
\end{equation}
where $h(Z)=\frac d2\log(2\pi e)$, and the KKT function $g(x;P)=i(x;P)-I(P)$, so that $\E_P[g(X;P)]=0$. The
following facts are known~\cite{c_smith_1971_amplitude_variance_constrained,g_sharma_shamai_2010_transition_points,c_shamai_bardavid_1995_quadrature_peak}.
\begin{itemize}
\item[(F1)] For every $A>0$, the capacity is achieved by a unique input $P_A$, which is invariant under rotations
(symmetric for $d=1$, with uniform phase for $d=2$), and whose modulus $|X|$ has finitely many support points, one of
them at $A$.
\item[(F2)] $P\in\Pc_A$ is optimal if and only if $g(x;P)\le0$ for all $|x|\le A$, with equality on the support of $P$.
\end{itemize}
For a rotation-invariant input, $g$ depends only on $r=|x|$, and we use the same symbol for its radial profile,
which extends to an even entire function of $r$. We write $g_A=g(\cdot;P_A)$ and denote by $Z_A$ the set of zeros
of $g_A$ in $[0,A]$, which is finite. We also use the even function $\psi(r)=g'(r)/r$, with $\psi(0)=g''(0)$.

The derivatives of $g$ have a simple form in terms of the posterior mean $m_P(y)=\E_P[X|Y=y]$ and covariance
$V_P(y)$, since $\nabla\log f_P(y)=m_P(y)-y$ and $\nabla^2\log f_P(y)=V_P(y)-\mathbb I_d$. In particular,
$g'(r)=r-\E[e\cdot m_P(re+Z)]$ and $g''(r)=1-\E[e^TV_P(re+Z)\,e]$ for a unit vector $e$, and, since $0\preceq
V_P\preceq A^2\mathbb I_d$,
\begin{equation}
1-A^2\le g''(r)\le1\,.
\label{eq:bounds}
\end{equation}
For $d=1$, with $v_P=V_P$ the posterior variance, moving the derivatives to the Gaussian weight gives
\begin{equation}
g^{(k+2)}(x)=\mathbb 1\{k=0\}-\int\He_k(t)\,\varphi_1(t)\,v_P(x+t)\,\mathrm{d}t\,,
\label{eq:dg}
\end{equation}
for $k\ge0$, where $\He_k$ are the Hermite polynomials ($\He_0=1$, $\He_1=t$, $\He_2=t^2-1$).

For $r\ge0$, let $\sigma_r$ be the uniform probability measure on the sphere $\{|x|=r\}$, i.e.,
$\frac12(\delta_{-r}+\delta_r)$ for $d=1$ and the uniform measure on the circle of radius $r$ for $d=2$, and let
$e_r=\varphi_d*\sigma_r$ be its output density. As a function of $\rho=|y|$,
\begin{equation}
e_r(\rho)=(2\pi)^{-d/2}e^{-(\rho^2+r^2)/2}\,{}_0F_1\Big(;\frac d2;\frac{r^2\rho^2}4\Big)\,,
\label{eq:er}
\end{equation}
i.e., $\varphi_1(\rho)e^{-r^2/2}\cosh(r\rho)$ for $d=1$ and $e^{-(\rho^2+r^2)/2}I_0(r\rho)/(2\pi)$ for $d=2$, where
$I_0$ is the modified Bessel function of the first kind; note that $e_0=\varphi_d$ and that $e_r$ is an entire
function of $r^2$. By (F1), we can restrict attention to rotation-invariant inputs with finitely many support
radii. We write such an input, with $n$ inner spheres (symmetric pairs for $d=1$, rings for $d=2$), as
\begin{equation}
P_\theta=w\,\sigma_A+\sum_{k=1}^nm_k\,\sigma_{r_k}+p_0\,\delta_0\,,
\label{eq:Ptheta}
\end{equation}
with $0<r_1<\dots<r_n<A$, positive masses, and $w=1-\sum_km_k-p_0$ the mass on the peak amplitude; the mass $p_0$ at the
origin is either absent or one of the unknowns, and we collect the parameters in $\theta=(m_1,\dots,m_n,[p_0],r_1,\dots,r_n)$.
Its output density is $f_\theta=we_A+\sum_km_ke_{r_k}+p_0e_0$. Since $\E_P[g(X;P)]=0$, the KKT conditions (F2) at
$P_\theta$ imply the stationarity system
\begin{equation}
i(r_k)=i(A)\,,\quad g'(r_k)=0\,,\quad k=1,\dots,n\,,
\label{eq:stat}
\end{equation}
together with $i(0)=i(A)$ when $p_0$ is present, where $i(r)=i(r;P_\theta)$: the values from the equalities of
(F2), and $g'(r_k)=0$ from its inequality, since each inner support radius is a maximum of $g$ on $[0,A]$.
Conversely, a solution of~\eqref{eq:stat} satisfies the equalities of (F2) on the support of $P_\theta$. The system~\eqref{eq:stat} has one equation per component of
$\theta$ and the amplitude as an additional unknown; near the CAID, Theorem~\ref{thm:nondeg} makes its solution set a
real-analytic one-dimensional branch. Along a
branch, we use the transition functions $G_0=g(0)$ and $H=g''(0)=\psi(0)$, i.e., the KKT function and its second
derivative at the origin: a zero of $G_0$ marks a candidate contact at the origin, where a mass may appear, and a
zero of $H$ a candidate opening of the mass at the origin into a pair or a ring; that the CAID changes there, and
forward, follows from the other KKT conditions and the crossing condition of Theorem~\ref{thm:normal}. In Sections~\ref{sec:resultsquad}--\ref{sec:beyond}, to distinguish the two channels,
we write $R$ for the peak amplitude of the quadrature channel.
\section{Structure of the Optimal Input}\label{sec:theory}

In this section, we study how $P_A$ depends on $A$, for both channels: the continuity of $P_A$ and the local
structure of its support, the localization of the changes at the origin, the nondegeneracy of the stationarity
system, the normal forms of the transitions and the derivatives of the capacity. Results known for $d=1$ are cited
where stated; the proofs, for both channels at once, are in Appendix~\ref{app:proofs} when not short.

\subsection{Continuity and Local Structure of the Support}

\begin{lemma}\label{lem:local}
The capacity and $A\mapsto P_A$ are continuous on $(0,\infty)$, the latter in the weak topology, and $g_A\to
g_{A^*}$ with all its derivatives, uniformly on compact sets, as $A\to A^*$. Moreover, for every $\varepsilon>0$
small enough and $A$ close enough to $A^*$:
\begin{itemize}
\item[(i)] every support radius of $P_A$ is within $\varepsilon$ of $Z_{A^*}$;
\item[(ii)] every support radius of $P_{A^*}$ has at least one support radius of $P_A$ within $\varepsilon$;
\item[(iii)] if $g_{A^*}'(A^*)>0$, $A$ is the only support radius of $P_A$ within $\varepsilon$ of $A^*$;
\item[(iv)] every $z\in Z_{A^*}\setminus\{A^*\}$ with $g_{A^*}''(z)<0$ has at most one support radius of $P_A$
within $\varepsilon$;
\item[(v)] if $0\in Z_{A^*}$, with $g_{A^*}''(0)=0$ and $g_{A^*}^{(4)}(0)<0$, the support of $P_A$ in the ball of
radius $\varepsilon$ is empty, or the origin with $g_A''(0)\le0$, or a single sphere $\{|x|=b\}$, $b>0$, with
$g_A''(0)>0$.
\end{itemize}
\end{lemma}

For $d=1$, Lemma~\ref{lem:local} is in~\cite[Props.~2--4, Thms.~2--3]{g_barletta_dytso_2026_evolution_of_support}.

\subsection{Zeros of the KKT Function}

The KKT function vanishes on the support and, at an appearance, also at a point outside it. The following theorem
shows that this point can only be the origin, and that all the support radii except the origin are nondegenerate. It
is proved in Appendix~\ref{app:proofs} by counting the zeros of $g$ in $u=r^2$ through the total positivity of the
noncentral chi-square kernel with $d$ degrees of freedom, which we prove also at the end point $u=0$, where the
classical results~\cite[Ch.~3]{karlin_1968_total_positivity} do not apply. For $d=1$, the theorem is due
to~\cite[Lemma~7, Thm.~2, Cor.~1]{g_barletta_dytso_2026_evolution_of_support}, with the Gaussian kernel, and it is
also in~\cite[Sec.~2.1]{g_fan_zou_gao_wang_2026_support_transitions_counting_law}.

\begin{theorem}\label{thm:zeros}
For every $A>0$, the KKT function $g_A$ of the CAID satisfies $g_A'(A)>0$ and $g_A''<0$ at every support radius in
$(0,A)$, and every zero of $g_A$ in $(0,A)$ is a support radius. Moreover, if $g_A(0)=0$ and the origin is not a
support point, then $g_A''(0)<0$, and if the origin is a support point with $g_A''(0)=0$, then $g_A^{(4)}(0)<0$.
\end{theorem}

\begin{corollary}\label{cor:origin}
Let $A^*>0$. For every $\varepsilon>0$ small enough and $A$ close enough to $A^*$, each support radius of $P_{A^*}$
in $(0,A^*]$ has exactly one support radius of $P_A$ within $\varepsilon$, and the other support radii of $P_A$ are
within $\varepsilon$ of the origin, where the support of $P_A$ is empty or the origin, unless $P_{A^*}$ has a mass at
the origin with $g_{A^*}''(0)=0$, in which case it is empty, the origin or a single sphere. Hence, the number of
support radii changes by at most one at a time, and the support changes only in four ways: a mass appears at the
origin or vanishes from it, or a mass at the origin opens into a sphere or a sphere closes into it. In particular,
every new pair or ring is born from a mass at the origin, and these changes occur at infinitely many amplitudes.
\end{corollary}

\begin{proof}
By Theorem~\ref{thm:zeros}, the hypotheses of Lemma~\ref{lem:local}(iii) and~(iv) hold at every support radius in
$(0,A^*]$, and $Z_{A^*}$ contains no other point of $(0,A^*]$, which gives the first statement away from the
origin. If the origin is a zero of $g_{A^*}$ that is not a support point, or a support point with $g_{A^*}''(0)<0$,
then $g_{A^*}''(0)<0$ by Theorem~\ref{thm:zeros}, so that, for $A$ close to $A^*$, $g_A$ is even and strictly concave
near the origin, where it can vanish only at $0$; if the origin is a support point with $g_{A^*}''(0)=0$, then
$g_{A^*}^{(4)}(0)<0$ by Theorem~\ref{thm:zeros}, and Lemma~\ref{lem:local}(v) applies. Hence, a sphere can appear only
from a mass at the origin, and the number of support radii can increase only when a mass appears at the origin.
Since this number is unbounded in
$A$~\cite{g_wang_barletta_dytso_2026_improved_lower_bound_cardinality,g_favano_ferrari_magarini_barletta_2021_ac_vector_gaussian},
masses appear at the origin, and open into spheres, infinitely often.
\end{proof}

No pair or ring is therefore born, split or lost at an interior point. Corollary~\ref{cor:origin} does not decide the
direction of each change: at a transition as in Theorem~\ref{thm:normal} below, the change occurs forward, i.e., a
mass appears or opens as $A$ grows, if the transversality derivative $G_0'$ or $H'$ is positive, and backward if it is
negative. In the scalar channel, every transition has been proved to be forward
in~\cite[Thm.~1.1]{g_fan_zou_gao_wang_2026_support_transitions_counting_law}, through the extended total positivity
of a kernel built from the Gaussian density and a Cauchy-Binet argument. Whether that argument extends to the
noncentral chi-square kernel with two degrees of freedom is open; hence, for the quadrature channel, we cannot prove
that every transition is forward. All the certified transitions of
both channels, and all those found numerically (Section~\ref{sec:beyond}), are forward; for the quadrature channel,
this is certified individually at all the $34$ transitions found up to $25.83$~dB.

\subsection{Nondegeneracy of the Stationarity System}

We set $\Phi(\theta,A)=I(P_\theta)$, with $P_\theta$ as in~\eqref{eq:Ptheta}. The derivatives of the output density
in the parameters are
\begin{equation}
v_{m_k}=e_{r_k}-e_A\,,\quad v_{p_0}=e_0-e_A\,,\quad v_{r_k}=m_k\,\partial_re_{r}\big|_{r=r_k}\,.
\end{equation}
The function $\Phi$ is not entire in the parameters, since a mixture with complex parameters has zeros, e.g., the
binary output density $\varphi_1(y)e^{-A^2/2}\cosh(Ay)$ vanishes at $A=i\pi(k+\frac12)/y$. Nevertheless, near any
admissible parameter point, the outer sphere dominates the density for large $|y|$, so that a holomorphic logarithm
of the density can be chosen on a common complex neighborhood, and $\Phi$ is real analytic
(Lemma~\ref{lem:ext} in Appendix~\ref{app:proofs}). In particular, we can differentiate under the integral.

\begin{lemma}\label{lem:hess}
The first derivatives of $\Phi$ are $\partial_{m_k}\Phi=i(r_k)-i(A)$, $\partial_{p_0}\Phi=i(0)-i(A)$ and
$\partial_{r_k}\Phi=m_k\,i'(r_k)$, where $i=i(\cdot;P_\theta)$, and
\begin{equation}
\nabla^2_\theta\Phi=-\Gamma+D+T\,,\qquad\Gamma_{jl}=\int\frac{v_jv_l}{f_\theta}\,\mathrm{d}y\,,
\end{equation}
where $D$ is diagonal, with $D_{r_kr_k}=m_k\,i''(r_k)$ and zero on the masses, and $T$ has only the entries
$T_{m_kr_k}=T_{r_km_k}=i'(r_k)$.
\end{lemma}

\begin{proof}
Since $\log f_\theta$ is radial, $i(r)=-\int e_r\log f_\theta\,\mathrm{d}y-h(Z)$. Since $\int\partial_jf_\theta=0$, we have
$\partial_j\Phi=-\int\partial_jf_\theta\,\log f_\theta$, which gives the first derivatives, and
$\partial_j\partial_l\Phi=-\int\partial_j\partial_lf_\theta\,\log f_\theta-\int\partial_jf_\theta\,\partial_lf_\theta/f_\theta$.
The density is linear in the masses, and the only nonzero second derivatives are
$\partial_{r_k}^2f_\theta=m_k\partial_r^2e_{r_k}$, which gives $D$, and $\partial_{m_k}\partial_{r_k}f_\theta=\partial_re_{r_k}$,
which gives $T$.
\end{proof}

Let $v_u=\Delta\varphi_d/(2d)$, i.e., $\varphi_1''/2$ for $d=1$ and $\frac14\Delta\varphi_2$ for $d=2$. As shown in the
proof of Theorem~\ref{thm:normal}, $v_u$ is the derivative of $e_{\sqrt u}$ in $u$ at $u=0$, i.e., the direction of
a sphere opening at the origin.

\begin{lemma}\label{lem:indep}
For distinct $0\le s_1<\dots<s_q$ and distinct $0<t_1<\dots<t_p$, the functions $e_{s_j}$, $\partial_re_r|_{r=t_k}$ and
$v_u$ are linearly independent. Consequently, $\Gamma$ is positive definite, also when it is extended by the direction
$v_{p_0}$ of a new mass at the origin or by the direction of $v_u$.
\end{lemma}

\begin{proof}
For $d=1$, the Fourier transforms are $e^{-\omega^2/2}$ times $\cos(s_j\omega)$, $\omega\sin(t_k\omega)$ and
$-\omega^2/2$, up to constant factors. The functions $\omega^ke^{is\omega}$ with distinct pairs $(k,s)$ are linearly
independent, so that a vanishing combination must vanish frequency by frequency. A frequency $s>0$ can be shared by
$\cos(s\omega)$ (degree $0$) and $\omega\sin(s\omega)$ (degree $1$), and the frequency $0$ by the constant and
$\omega^2$: in both cases the degrees differ. For $d=2$, the Hankel transforms are $e^{-k^2/2}$ times $J_0(s_jk)$,
$-kJ_1(t_kk)$ and $-k^2/4$, which, on the imaginary axis $k=it$, become $I_0(s_jt)$, $tI_1(t_kt)$ and $t^2/4$, up to
signs. Since $I_0(rt)$ and $I_1(rt)$ grow as $e^{rt}/\sqrt{2\pi rt}$, in a vanishing combination the terms with the
largest radius dominate as $t\to\infty$, the one with $tI_1$ by a factor $t$, so that their coefficients vanish; by
induction, all the coefficients vanish, since at $s=0$ the constant and $t^2$ are independent. In both cases, the
directions $v_{m_k}$ and $v_{p_0}$ are obtained from distinct $e_s$ by an injective linear map, so that all the
directions are linearly independent, and their Gram matrix in $L^2(1/f_\theta)$ is positive definite. The integrals
are finite, since $f_\theta\ge w\,e_A$ and the squares of the directions, divided by $e_A$, decay as
$e^{-|y|^2/2+c|y|}$.
\end{proof}

\begin{theorem}\label{thm:nondeg}
Let $\theta_A$ be the parameters of $P_A$. Then $\nabla_\theta^2\Phi(\theta_A,A)$ is negative definite, and the
stationarity system~\eqref{eq:stat} has a nonsingular Jacobian with respect to $\theta$ at $\theta_A$. Moreover, on
every open interval of amplitudes on which the number of inner spheres and the presence of a mass at the origin are
fixed, $A\mapsto\theta_A$ and $A\mapsto C(A)$ are real analytic.
\end{theorem}

\begin{proof}
At $P_A$, every inner support radius is a maximum of $g\le0$, so that $i'(r_k)=g'(r_k)=0$, hence $T=0$, and
$g''(r_k)\le0$, hence $D\preceq0$. By Lemma~\ref{lem:indep}, $\nabla^2_\theta\Phi=-\Gamma+D\prec0$. The stationarity
system is $\Delta\nabla_\theta\Phi=0$, with $\Delta=\mathrm{diag}(1,\dots,1,1/m_1,\dots,1/m_n)$, and at a zero of
$\nabla_\theta\Phi$ its Jacobian is $\Delta\nabla^2_\theta\Phi$, which is nonsingular. On an interval as in the
statement, the analytic implicit function theorem gives, near every $A_0$, an analytic $\theta(A)$ that is the only
zero of $\nabla_\theta\Phi(\cdot,A)$ in a neighborhood $N$ of $\theta_{A_0}$. By Lemma~\ref{lem:local}(i) and~(ii), as
$A\to A_0$, the support radii of $P_A$ approach $Z_{A_0}$, and every support radius of $P_{A_0}$ attracts at least
one of them; since their number is fixed, each attracts exactly one, and the masses converge by weak convergence.
Hence, $\theta_A\in N$ and $\theta_A=\theta(A)$ for $A$ close to $A_0$, and $C(A)=\Phi(\theta_A,A)$ is analytic.
\end{proof}

The Hessian of Theorem~\ref{thm:nondeg} is taken in the coordinates of the support structure of $P_A$ itself: a
representation with a zero mass or a sphere of radius $0$ is degenerate in the radius of that sphere, and near a
transition we use instead the parameters $p_0$ and $u=b^2$ of Theorem~\ref{thm:normal}.
Theorem~\ref{thm:nondeg} holds at every amplitude, including the transitions, and it does not use
Theorem~\ref{thm:zeros}, since $g''\le0$ at the inner support radii already gives $D\preceq0$. In particular, it
explains why the validated continuation of Section~\ref{sec:method} never meets a singular Jacobian along a branch.
For the scalar channel, the invertibility of the Jacobian is also proved, with the same Gram structure,
in~\cite[Sec.~2]{g_fan_zou_gao_wang_2026_support_transitions_counting_law}.

\subsection{Normal Forms of the Transitions}

We call transition an amplitude at which the number of support radii of $P_A$, or the presence of a mass at the
origin, changes. By Corollary~\ref{cor:origin}, a transition is either the appearance of a mass at the origin, or the
opening of the mass at the origin into a sphere, i.e., a symmetric pair for $d=1$ and a ring for $d=2$, or the
reverse of one of them.

\begin{theorem}\label{thm:normal}
Let $\bar A>0$.
\begin{itemize}
\item[(a)] (A new mass at the origin.) If $0\notin\mathrm{supp}\,P_{\bar A}$, $g_{\bar A}(0)=0$, and $G_0'(\bar
A)>0$ along the analytic branch $\theta_{\rm old}(A)$ through $\theta_{\bar A}$ of Theorem~\ref{thm:nondeg}, then there are $\delta>0$ and
analytic $(\theta(A),p_0(A))$ on $(\bar A-\delta,\bar A+\delta)$, with $p_0(\bar A)=0$, such that, for $A\in(\bar
A-\delta,\bar A]$, $P_A=P_{\theta_{\rm old}(A)}$, without a mass at the origin, for $A\in(\bar
A,\bar A+\delta)$, $P_A$ is the input with parameters $(\theta(A),p_0(A))$, and
\begin{equation}
p_0(A)=\frac{G_0'(\bar A)}{\sigma_0}\,(A-\bar A)+O\big((A-\bar A)^2\big)\,,
\label{eq:m0}
\end{equation}
where $\sigma_0=\Gamma_{00}-\Gamma_{0\theta}(\Gamma_{\theta\theta}-D_{\theta\theta})^{-1}\Gamma_{\theta0}$ is computed at
$\theta_{\bar A}$, with the index $0$ referring to $v_{p_0}$, and
\begin{equation}
0<\sigma_0\le\int\frac{(e_0-e_{\bar A})^2}{f_{\bar A}}\,\mathrm{d}y\,.
\end{equation}
\item[(b)] (A sphere opening at the origin.) If $P_{\bar A}$ has a mass $\bar p_0>0$ at the origin, $g_{\bar
A}''(0)=0$, and $H'(\bar A)>0$ along the analytic branch $\theta_{\rm old}(A)$ through $\theta_{\bar A}$, then there are $\delta>0$ and
analytic $(\eta(A),p_0(A),u(A))$ on $(\bar A-\delta,\bar A+\delta)$, where $\eta$ are the parameters of the other
spheres, with $u(\bar A)=0$, such that, for $A\in(\bar A-\delta,\bar A]$, $P_A=P_{\theta_{\rm old}(A)}$, with its
mass at the origin, for $A\in(\bar A,\bar A+\delta)$, the mass at the origin of $P_A$ is
replaced by a sphere of radius $b(A)=\sqrt{u(A)}$ with mass $p_0(A)$, and
\begin{equation}
b(A)^2=\frac{H'(\bar A)}{\sigma_u}\,(A-\bar A)+O\big((A-\bar A)^2\big)\,,
\label{eq:b}
\end{equation}
where
\begin{equation}
-\frac{g_{\bar A}^{(4)}(0)}6<\sigma_u\le-\frac{g_{\bar A}^{(4)}(0)}6+2\bar p_0\int\frac{v_u^2}{f_{\bar A}}\,\mathrm{d}y\,.
\end{equation}
\end{itemize}
\end{theorem}

In the proof, the mass at the origin of case (b) is replaced by a sphere of squared radius $u$, whose output density
is the sphere mean $e_{\sqrt u}=\sum_{k\ge0}(u/4)^k\Delta^k\varphi_d/(k!\,(d/2)_k)$, an entire function of $u$. The
derivative of the mutual information in $u$ is $\frac{p_0}2\psi(\sqrt u)$, which reduces to $\frac{p_0}2H$ at $u=0$:
$H$ plays for the new sphere the role that $G_0$ plays for the mass at the origin. The KKT inequality near the
origin follows from the concavity of $g$ in $u=r^2$, since $d^2g/du^2=\psi'(r)/(4r)\to g^{(4)}(0)/12<0$. For
$d=1$, $\Delta^k\varphi_1/(4^kk!\,(1/2)_k)=\varphi_1^{(2k)}/(2k)!$, so that $e_{\sqrt u}$ is the Taylor series of
$\frac12(\varphi_1(\cdot-b)+\varphi_1(\cdot+b))$ in $b^2$.

By Theorem~\ref{thm:zeros}, at a transition as in Theorem~\ref{thm:normal}, $g_{\bar A}'(\bar A)>0$, $g_{\bar A}''<0$
at the inner support radii, the zeros of $g_{\bar A}$ are the support radii and, in case (a), the origin, with
$g_{\bar A}''(0)<0$, and, in case (b), $g_{\bar A}^{(4)}(0)<0$. The only hypotheses of Theorem~\ref{thm:normal} are
therefore the transversality conditions $G_0'(\bar A)>0$ and $H'(\bar A)>0$. We call a transition transversal if the
relevant derivative, $G_0'$ at an appearance and $H'$ at an opening, is nonzero, and forward transversal if it is
positive. Here $G_0'$ and $H'$ are total derivatives along the restricted branch $\theta_{\rm old}$, on which the new variable is zero, i.e.,
the branch of Theorem~\ref{thm:nondeg} through $\theta_{\bar A}$; at a forward transversal transition, it is the CAID
just below $\bar A$ (Theorem~\ref{thm:normal}). If one of them were negative, the change would occur backward: the
restricted branch would be the CAID just above $\bar A$, and the sign of the jump of Corollary~\ref{cor:jump} would be
reversed; if it vanished, the exponents of the normal forms could change. For $d=1$, they hold at every transition
by~\cite[Sec.~2.2]{g_fan_zou_gao_wang_2026_support_transitions_counting_law}, which also shows the linear start of
the new mass and of the squared radius~\cite[Sec.~2.3]{g_fan_zou_gao_wang_2026_support_transitions_counting_law}.
For both channels, the certificates verify them at the certified transitions. The parameters in which the branches
are analytic, $p_0$ and $u=b^2$, are those used for the validated continuation near the transitions in
Section~\ref{sec:method}. Just above a transition, the derivatives of the continuing radii and masses contain an additional term, e.g.,
$-(\nabla^2_{\theta\theta}\Phi)^{-1}\nabla_\theta\partial_{p_0}\Phi\;p_0'(\bar A)$ at an appearance, so that they can
have a kink at the transition, while the outer radius $A$ never has one.

\subsection{The Derivatives of the Capacity}

\begin{theorem}\label{thm:slope}
$C$ is continuously differentiable on $(0,\infty)$, with
\begin{equation}
C'(A)=w_A\,g_A'(A)=\frac{\mathrm{mmse}(X_A\,|\,X_A+Z)}A\,,
\label{eq:slope}
\end{equation}
where $w_A=P_A(\{|X|=A\})$, $X_A\sim P_A$, and $\mathrm{mmse}(X|Y)=\E|X-\E[X|Y]|^2$. Moreover, $g_A'(A)=
\E\big[A-e\cdot\E_{P_A}[X|Y]\,\big|\,X=Ae\big]$ for every unit vector $e$.
\end{theorem}

For the scalar channel, the continuity of $C'$ is also stated
in~\cite[Thm.~1.1]{g_fan_zou_gao_wang_2026_support_transitions_counting_law}. The proof, in
Appendix~\ref{app:proofs}, is an envelope argument on a fixed feasible
set~\cite{milgrom_segal_2002_envelope}, together with the I-MMSE identity~\cite{guo_shamai_verdu_2005_immse} for the
inputs $AU$ with a fixed law of $U$. It does not need the structure of the support, and it covers the transitions,
where the radii and the masses of the CAID can have a kink; given the existence and continuity of $C'$, the MMSE
expression follows from these two tools. In words, the slope of the capacity is the mass on the peak amplitude times
the bias of the conditional-mean estimator there, and $w_A\,g_A'(A)$ is the multiplier of the peak constraint. For
the binary input, the equality of the two expressions is the classical identity
$\E[\tanh(A^2+AZ)]=\E[\tanh^2(A^2+AZ)]$.

\begin{corollary}\label{cor:jump}
$C$ is real analytic between transitions. At a transition as in Theorem~\ref{thm:normal}(a),
\begin{equation}
J=C''(\bar A^+)-C''(\bar A^-)=\frac{G_0'(\bar A)^2}{\sigma_0}>0\,,
\end{equation}
and at a transition as in Theorem~\ref{thm:normal}(b),
\begin{equation}
J=C''(\bar A^+)-C''(\bar A^-)=\frac{\bar p_0}2\,\frac{H'(\bar A)^2}{\sigma_u}>0\,.
\end{equation}
Moreover, let $C_{\rm old}(A)$ be the mutual information of the input on the restricted branch, which is the CAID
just below $\bar A$, continued above $\bar A$ with the same support structure and with its parameters reoptimized
along that branch.
Then
\begin{equation}
C(A)-C_{\rm old}(A)=\frac J2\,(A-\bar A)^2+O\big((A-\bar A)^3\big)\,.
\label{eq:loss}
\end{equation}
\end{corollary}

\begin{proof}
Along an analytic branch, $C'=\partial_A\Phi$ and $C''=\Phi_{AA}-\beta^TN^{-1}\beta$, where $N$ is the Hessian of
$\Phi$ in the unknowns and $\beta=\partial_A\nabla\Phi$. On the right of an appearance, the unknowns include $p_0$, and
the block inverse gives $\beta^TN^{-1}\beta=\beta_\theta^TN_{\theta\theta}^{-1}\beta_\theta+\kappa^2/S$, with
$S=-\sigma_0$ and $\kappa=\beta_0-N_{0\theta}N_{\theta\theta}^{-1}\beta_\theta=G_0'(\bar A)$, the derivative of
$\partial_{p_0}\Phi=G_0$ along the old branch. At an opening, the component of the gradient in $u$ is $\frac{p_0}2H$,
so that $\kappa=\frac{\bar p_0}2H'(\bar A)$ and $S=-\frac{\bar p_0}2\sigma_u$. For the last statement, the input of the
old branch is admissible for $A$ slightly above $\bar A$, $C$ and $C_{\rm old}$ are analytic on $[\bar A,\bar
A+\delta)$ and equal at $\bar A$, their first derivatives, $\partial_A\Phi$, depend only on the input and are equal
at $\bar A$, and their second derivatives at $\bar A$ differ by $J$, since $C_{\rm old}''(\bar A)=C''(\bar A^-)$: by
Theorem~\ref{thm:normal}, the restricted branch is the CAID on $(\bar A-\delta,\bar A]$.
\end{proof}

In the language of phase transitions, with the amplitude as the control parameter, the forward transversal transitions are
of the second order: $C$ and $C'$ are continuous, while $C''$ jumps. Both jumps equal the derivative of the transition function times the initial rate of
the new variable, i.e., $G_0'\,p_0'$ and $\frac{\bar p_0}2H'\,(b^2)'$, and an input that ignores a new mass or a new
sphere loses only a second-order amount, with a constant $J/2$ that decreases quickly with the amplitude
(Section~\ref{sec:constants}). For the scalar channel, the jump is also obtained
in~\cite[Sec.~2.3]{g_fan_zou_gao_wang_2026_support_transitions_counting_law}, as the square of the derivative of the
reduced transition function divided by a Schur complement. For both channels, it is obtained at the first
transitions in~\cite[Thms.~2--4]{g_liu_xu_xu_2026_certified_support_transitions}, in the form of the rate
loss~\eqref{eq:loss}. Away from the transitions, the CAID is a strict local maximum also in the directions that add a
sphere or a mass, by Theorems~\ref{thm:zeros} and~\ref{thm:nondeg}, but the loss can be small: splitting a sphere of
mass $m$ and radius $r$ into two at $r\pm\delta$ costs about $\frac m2|g''(r)|\delta^2$, and moving a small mass
$\varepsilon$ to the origin costs, to first order, $\varepsilon|g(0)|$, which is small when $g(0)$ is close to zero.
This is why numerically computed capacities can be accurate even when the computed support is not.
\section{Computer-Assisted Certification}\label{sec:method}

In this section, we describe the method for the scalar channel, and, in Section~\ref{sec:methodquad}, the changes
required by the quadrature channel.

\subsection{Ball Arithmetic and Rigorous Integration}

All computations are performed in ball arithmetic with the Arb library, through its Python interface
\texttt{python-flint}. Every real number is represented by a ball, i.e., a midpoint and a radius, and every
operation returns a ball that contains the exact result for all values in the input
balls~\cite{johansson_2017_arb}. The integrals in~\eqref{eq:i} and~\eqref{eq:dg} are computed on a finite window
$[-L,L]$ with the rigorous integrator of Arb~\cite{johansson_2018_integration}, and the tails are bounded
explicitly. For example, since $\varphi_1(|y|+A)\le f_P(y)\le(2\pi)^{-1/2}$, we have
$0\le-\log f_P(x+t)\le\frac12\log(2\pi)+(|t|+2A)^2/2$ for $|x|\le A$, and the tail of~\eqref{eq:i} is bounded by
Gaussian moments of order up to two; the tails of~\eqref{eq:dg} are bounded with $0\le v_P\le A^2$. The window is
chosen so that the tails are below the working precision, $80$ bits unless stated otherwise. The integrator requires
an integrand that is holomorphic on a complex neighborhood of the path. Since $f_P$ has complex zeros, the logarithm
is evaluated with the check of Arb that flags the complex balls that meet its branch cut, so that the integrator
subdivides them; an integral that cannot be enclosed is replaced by the whole real line, which fails every
subsequent sign test.

A naive evaluation of the integrands with ball arguments loses the correlations between quantities that depend on
the same parameters, e.g., between the evaluation point $x=A$ and the support point $x_j=A$, and the resulting
enclosures are too wide to be useful. We therefore write all integrands in terms of the offsets $O_j=x-x_j$, so that
$f_P(x+t)=\sum_jp_j\varphi_1(t+O_j)$, and pass the offsets explicitly: for instance, $O_j=0$ exactly when $x$ and $x_j$
are the same point. Similarly, the posterior moments are computed around an exact center, since $v_P$ does not
depend on it.

\subsection{Krawczyk Test}\label{sec:krawczyk}

Let $F(z,\lambda)=0$ be the stationarity system~\eqref{eq:stat}, with unknowns $z\in\R^m$ and parameter $\lambda$,
and let $J_F=\partial F/\partial z$. Given a box $\Zb$ around an approximate solution $\tilde z$ at $\lambda_m$, a
ball $\Lambda=[\lambda_m-\varepsilon,\lambda_m+\varepsilon]$, and a preconditioner $Y\approx J_F(\tilde
z,\lambda_m)^{-1}$, the parametric Krawczyk operator is
\ifonecol
\begin{equation}
\Kr(\Zb,\Lambda)=\tilde z-YF(\tilde z,\lambda_m)-Y\,\partial_\lambda F(\tilde z,\Lambda)\,[-\varepsilon,\varepsilon]
+\big(\mathbb I-YJ_F(\Zb,\Lambda)\big)(\Zb-\tilde z)\,.
\label{eq:krawczyk}
\end{equation}
\else
\begin{multline}
\Kr(\Zb,\Lambda)=\tilde z-YF(\tilde z,\lambda_m)-Y\,\partial_\lambda F(\tilde z,\Lambda)\,[-\varepsilon,\varepsilon]\\
+\big(\mathbb I-YJ_F(\Zb,\Lambda)\big)(\Zb-\tilde z)\,.
\label{eq:krawczyk}
\end{multline}
\fi
Here $\Zb$ is centered at $\tilde z$, and $J_F(\Zb,\Lambda)$ is an interval matrix that contains $J_F(z,\lambda)$ at
every feasible point $(z,\lambda)$ of $\Zb\times\Lambda$, i.e., with nonnegative masses, $w$ included, and support
points in $[0,A]$. For the scalar channel, the bounds hold only at feasible points, since they use posterior
probabilities (Appendix~\ref{app:checks}); those of the quadrature channel hold on whole boxes, which the drivers
check to lie in their domain, slightly negative masses included (Appendix~\ref{app:checks}). The Krawczyk argument applies the mean value theorem
on two kinds of segments, which must be feasible: (i) at fixed $\lambda\in\Lambda$, from $\tilde z$ to a point of the
slice $\Zb_\lambda'=\{z\in\Zb:(z,\lambda)\text{ feasible}\}$; (ii) from $(\tilde z,\lambda_m)$ to $(\tilde
z,\lambda)$, for the term in $\partial_\lambda F(\tilde z,\Lambda)$. In the unknowns, i.e., the support points, the
masses and $A$, the constraints are linear, so that each slice is convex ($u$ is only ever the parameter), and the
points and masses are affine in $\lambda$, or increasing in $u$: (i) and (ii) hold if $(\tilde z,\lambda)$ is feasible
at both ends of $\Lambda$, which a verifier checks at every step of the scalar channel, from the recorded center and
the exact ends, including the first balls, where the new mass or $u$ is zero. If $\Kr(\Zb,\Lambda)$ lies in the
interior of $\Zb$ and is feasible, then, for every $\lambda\in\Lambda$, the system has a unique solution $z(\lambda)$
in $\Zb_\lambda'$, which lies in $\Kr(\Zb,\Lambda)$, and every matrix in $J_F(\Zb,\Lambda)$ is nonsingular, so that
$z(\lambda)$ is the branch of the implicit function theorem~\cite{neumaier_1990_interval_methods}: every matrix in
$\mathbb I-YJ_F(\Zb,\Lambda)$ is a contraction in a scaled maximum norm, and $z-YF(z,\lambda)\in\Kr(\Zb,\Lambda)
\subset\Zb_\lambda'$ for $z\in\Zb_\lambda'$. In one dimension, the
containment also implies $YJ_F(\Zb,\Lambda)\subset(0,2)$, i.e., $F$ is strictly monotone in $z$ on the box. The
derivative $z'(\lambda)=-J_F^{-1}\partial_\lambda F$ is then enclosed over $\Zb\times\Lambda$ by a preconditioned
residual bound for the linear system. All entries of $J_F$ and $\partial_\lambda F$ are integrals of the same kind
as~\eqref{eq:dg}, with explicit tail bounds, and they include the motion of the evaluation points, e.g.,
$\partial_A[i(A)]$ contains $g'(A)$. The box $\Zb$ has radii proportional to $|z_k'(\lambda_m)|\varepsilon$, bounded
from below by $0.1\max_k|z_k'(\lambda_m)|\varepsilon$, so that it follows the branch also where a component has a
turning point.

\subsection{Global Check}

Once $z(\lambda)$ is enclosed, we must prove that $g(x;\lambda)<0$ for all $x\in[0,A]$ outside the support and for
all $\lambda\in\Lambda$. To keep the support point $A$ fixed, we use the scaled variable $\tau=x/A\in[0,1]$, and to
avoid the loss of the dependency between $\lambda$ and $z(\lambda)$ we use a mean-value form along the branch: for
every quantity $Q(\lambda)$, e.g., the value of $g$ at a fixed $\tau$,
\begin{equation}
Q(\Lambda)\subseteq Q(\lambda_m)+\frac{dQ}{d\lambda}\big(\Lambda,\Zb\big)\,[-\varepsilon,\varepsilon]\,,
\label{eq:mv}
\end{equation}
where the total derivative includes the derivative of the branch, $dQ/d\lambda=\partial_\lambda Q+\nabla_zQ\cdot
z'(\lambda)$. On an interval of $\tau$ of radius $\rho$ around $\tau_m$, the value of $g$ is then bounded by
$G+A|g'|\rho+A^2M_2\rho^2/2$, where $G$ is the enclosure~\eqref{eq:mv} at $\tau_m$ and $M_2\ge0$ an upper bound of
$g''$ on the interval (only an upper bound is needed): either $\max(1,A^2-1)$, which bounds $|g''|$
by~\eqref{eq:bounds}, or, when it is not sufficient, the positive part of a local upper bound of $g''$. A branch-and-bound in $\tau$ bisects the intervals until this bound is negative.

The branch-and-bound cannot work near the support points, where $g$ vanishes, and there we use local arguments.
Near $x=A$, we use $g(A)=0$, $g'(A)>0$ and the global bound $\max(1,A^2-1)$ of $|g''|$, which give $g(x)<0$ for
$0<A-x<2g'(A)/\max(1,A^2-1)$. Near an
inner support point $a$, we use $g(a)=g'(a)=0$ and an enclosure of $g''$ on an interval around $a$: if $g''<0$ there,
$g$ is strictly concave and negative except at $a$. Near the origin, when it is a support point,
$g(0)=g'(0)=g'''(0)=0$, so that
\begin{equation}
g''(x)\le H_{\rm up}+\frac{x^2}2\max_{[0,\delta]}g''''\,,\qquad0\le x\le\delta\,,
\label{eq:origin}
\end{equation}
where $H_{\rm up}$ is an upper bound of $H=g''(0)$ on $\Lambda$, obtained with~\eqref{eq:mv}; if the right-hand
side is negative on $(0,\delta]$, then $g<0$ there. This holds also with $H_{\rm up}=0$, as on the last steps before
an opening, since the term in $x^2$ is then negative for $x>0$. When the origin is not a support point and the inner support
points $\pm a$ are close to it, we use instead a Hermite argument: since $g(\pm a)=g'(\pm a)=0$, we have
$g(x)=g''''(\xi)(x^2-a^2)^2/24$, so that $g''''<0$ on $[0,d]$, with $d\ge a$, gives $g<0$ on $[0,d]$ except at $a$.

\subsection{Validated Continuation}

\begin{table*}[t]
\centering
\caption{Branches of the Validated Continuation and Cost of the Certificates}
\label{tab:branches}
\footnotesize
\setlength{\tabcolsep}{3pt}
\begin{adjustbox}{max width=\textwidth}
\begin{tabular}{@{}llllrr@{}}
\toprule
range & support & parameter & unknowns & steps & core-h\\
\midrule
\multicolumn{6}{@{}l}{\emph{Scalar channel} ($80$ bits)}\\
$(\bar A_1,\bar A_2]$ & $\{0,\pm A\}$ & $A$ & $p_0$ & $102$ & $0.08$\\
$(\bar A_2,\bar A_3]$ & $\{\pm a,\pm A\}$ & $u=a^2$, then $a$ & $A,q_a$ & $631$ & $1.6$\\
$(\bar A_3,\bar A_4]$ & $\{0,\pm a,\pm A\}$ & $p_0$ ($p_0\le0.1$), then $A$ & $A,a,q_a$ / $a,q_a,p_0$ & $4080$ &
$22.5$\\
$(\bar A_4,\bar A_5]$ & $\{\pm b,\pm a,\pm A\}$ & $u=b^2$ ($b\le0.05$), then $b$ & $A,a,q_a,q_b$ & $9334$ & $107.4$\\
$(\bar A_5,\bar A_6]$ & $\{0,\pm b,\pm a,\pm A\}$ & $p_0$ ($p_0\le0.05$), then $A$ & $A,a,b,q_a,q_b$ /
$a,b,q_a,q_b,p_0$ & $27372$ & $363.4$\\
\midrule
\multicolumn{6}{@{}l}{\emph{Quadrature channel} ($80$ bits)}\\
$(\bar R_1,\bar R_2]$ & origin, $R$ & $R$ & $p_0$ & $101$ & $3.5$\\
$(\bar R_2,\bar R_3]$ & $a$, $R$ & $u=a^2$ ($a\le0.05$), then $a$ & $R,q_a$ & $483$ & $127$\\
$(\bar R_3,\bar R_4]$ & origin, $a$, $R$ & $p_0$ ($p_0\le0.01$), then $R$ & $R,q_a,a$ / $q_a,a,p_0$ & $533$ & $414$\\
$(\bar R_4,\bar R_5]$ & $b$, $a$, $R$ & $u=b^2$ ($u\le0.01$), then $b$ ($b\le1.1$), then $R$ & $R,q_a,a,q_b$ /
$q_a,a,q_b,b$ & $1720$ & $4743$\\
\bottomrule
\end{tabular}
\end{adjustbox}\\[2pt]
{\footnotesize $p_0$: mass at the origin; $q_a$, $q_b$: total masses of the inner spheres of radii $a$ and $b$, with
$b$ the newest one. For the quadrature channel, the support is given by the ring radii. Core-h: core-hours on an Intel Xeon Gold 5520+, summed over the parallel chunks of the range.}
\end{table*}

The continuation covers the range of the parameter of a branch with consecutive balls that share their end points.
On each ball, the parametric Krawczyk test encloses the branch and its derivative, the masses are checked to be
positive, and the global check proves the KKT inequality. The step size is increased after a successful step and
halved after a failure. The branches are listed in Table~\ref{tab:branches}. On the branch born at an appearance, the
natural parameter near the transition is the new mass $p_0$, as suggested by Theorem~\ref{thm:normal}(a): at $p_0=0$,
the system reduces to the system of the previous branch plus $G_0=0$, i.e., to the system that defines the
transition, whose Jacobian is nonsingular. On the branch born at an opening, the natural parameter is $u=b^2$, as
suggested by Theorem~\ref{thm:normal}(b), and the equation $g'(b)=0$ is replaced by $\psi(b)=g'(b)/b=0$, written without
division by $b$ in terms of the entire function $\sinh z/z$; the $u$-derivatives are also written without division
by $b$. Since every equation is even in $b$, the derivatives in $b$ vanish at $b=0$, but their enclosures on a ball
that contains the origin do not see this cancellation, which is a further reason to use $u$. In the first step, the
ball $[0,\sqrt u]$ of $b$ is much wider than the ball of $u$, so that the steps start at $u\approx10^{-6}$ and grow
geometrically. Away from the transition, we switch to the parameter $A$ or $b$ when the first parameter becomes ill
conditioned or slow: on the five-point branch, $A'(p_0)$ grows to about $30$ near $\bar A_4$, and, near $\bar A_5$, a
step in $p_0$ covers two to five times more amplitude than a step in $A$. The same parameters are used near the first
transitions in~\cite{g_liu_xu_xu_2026_certified_support_transitions}.

Every amplitude in the range is covered by the continuation. For a branch parametrized by $A$, this is direct. For a
branch parametrized by another variable $\lambda$, we need the certified branch $A(\lambda)$ to be continuous. On
each ball the Krawczyk test gives a continuous solution in its box, but local uniqueness alone does not exclude that
two consecutive boxes contain different roots at their common end point. Each step therefore also encloses, by a
point Krawczyk test, the root at the right end of its ball, and checks that this enclosure lies in its own box and in
the box of the next step. Since the root of each box at the common end point is unique, the two boxes contain the
same root there, and the certified branch is continuous. The same check links the two parameterizations at a change
of parameter, and the continuation to the box of the Krawczyk test that encloses the transition. Then every $A$
between the end values is $A(\lambda)$ for some $\lambda$, by the intermediate value theorem. This argument does not
need the continuity of the CAID in $A$. Each step is turned into a statement on the CAID by the following
proposition, which follows from (F1) and (F2).

\begin{proposition}\label{prop:cert}
Let $\Lambda$ be a ball of the parameter of a branch, and assume that
\begin{itemize}
\item[(a)] the parametric Krawczyk test succeeds on $\Zb\times\Lambda$;
\item[(b)] on $\Zb\times\Lambda$, the masses are positive and the support radii are ordered, $0<r_1<\dots<r_n<A$;
\item[(c)] for every $\lambda\in\Lambda$, $g(r;P_{z(\lambda)})\le0$ for every $r\in[0,A]$.
\end{itemize}
Then, for every $\lambda\in\Lambda$, $P_{z(\lambda)}$ is the CAID at the amplitude $A(\lambda)$.
\end{proposition}

In (b), it suffices that the masses are positive and the radii ordered on the enclosure of the root given by the
Krawczyk test, which contains $z(\lambda)$ for every $\lambda\in\Lambda$; $\Zb$ is used only to bound the derivatives,
at its feasible points, as described above. This holds also on the first balls and on the conditional steps below,
whose boxes are of the same kind.

\emph{First balls of a branch.} On the branches parametrized by the new mass $p_0$ or by the squared radius $u$ of the
new sphere (all the branches of Table~\ref{tab:branches} except the first one of each channel), the first ball is
$[0,\varepsilon]$. At its left end, the input defined by the parameters is the
input of the preceding branch at the transition: a zero mass at the origin contributes nothing, and a sphere of
radius $0$ is the mass at the origin, whose output density $e_{\sqrt u}$ is $e_0$ at $u=0$. There, condition (b) is
required of the other masses and radii, which stay positive and ordered on the whole ball, and the new parameter is
positive for $\lambda>0$. The proof of Proposition~\ref{prop:cert} uses only that $P_{z(\lambda)}$ is a feasible input
with $g\le0$, equal to zero on its support, so that it holds also at $\lambda=0$, where it identifies the CAID at the
transition. The global check proves (c) on the whole ball, including $\lambda=0$, with the arguments near the origin given above and in
Section~\ref{sec:methodquad}. The start link of Section~\ref{sec:method} identifies the root at $\lambda=0$ with the end of the preceding
branch, and the next steps follow by the links between consecutive balls; no step relies on the unspecified
neighborhood of Theorem~\ref{thm:normal}.

On the first branch of each channel, $(\bar A_1,\bar A_2]$ and $(\bar R_1,\bar R_2]$, the parameter is the amplitude,
and the only unknown, the mass $p_0$ at the origin, is enclosed by a monotone bracket instead of the Krawczyk test: with
$F(A,p)=i(0)-i(A)$ for the input with mass $p$ at the origin, each step proves $\partial_pF<0$ on the ball times a
bracket $[p_-,p_+]$, with $F>0$ at $p_-$ and $F<0$ at $p_+$, so that $F(A,\cdot)$ has a unique root $p_0(A)$ in the
bracket. The first ball starts just below the transition, with $p_-=0$, where $F(A,0)$ is the transition function
$G_0$ of the single-sphere input, which is increasing on the ball and vanishes at $\bar A_1$, resp.\ $\bar
R_1$~\cite{g_dytso_al_poor_shamai_2019_peak_vector_estimation}. Hence $p_0(A)>0$ exactly for $A$ above the transition,
and the claim of the first ball is restricted to these amplitudes; the transition itself is covered by the single-sphere
range. On the claimed amplitudes, the root lies in the bracket, which is the box on which the other conditions of the
step are proved.

\begin{proof}
By (a), $z(\lambda)$ solves~\eqref{eq:stat}, so that $g=0$ on the support. By (b), $P_{z(\lambda)}$ is a feasible
input with the given support structure, and, by (c) and the rotation invariance of $g$, $g\le0$ on the ball of radius
$A$. Hence, $P_{z(\lambda)}$ is optimal by (F2), and it is the CAID by (F1).
\end{proof}

Condition (c) is proved by the global check, with strict inequality outside the support, except at the origin at an
appearance, where $g(0)=0$ without a mass and nonpositivity suffices. On the last steps before a
transition, it holds only for the values of $\lambda$ up to the root of the transition function, as described below.
The range of a branch can be split into chunks with exact end points, processed in parallel.

\subsection{Transitions}

A transition is the end of a branch where one of the strict inequalities of the certificate becomes an equality. At
an appearance, $G_0$, which is negative before the transition, vanishes, with $g''(0)<0$. At an opening, $H$, which
is negative before the transition, vanishes, with $g''''(0)<0$. In both cases, we enclose the transition by a
one-dimensional Krawczyk test on the transition function along the branch, which proves that the transition function
is strictly monotone on a ball $\Lambda^*$ of the parameter and has a unique root there; we also check its sign at the
ends of $\Lambda^*$.
On the last steps before the transition, the margins of the certificate go to zero, and a direct enclosure of the sign
of the transition function would require steps that shrink to zero. On these steps, which may reach past the root, we
use the sign of the transition function implied by its monotonicity on $\Lambda^*$, e.g., $H\le0$
in~\eqref{eq:origin}, and the step proves condition (c) only up to the root. When these conditional steps start below
$\Lambda^*$, as at $\bar A_5$, each of them also proves that the transition function is increasing on its own box, so
that, with a negative value at the start, it is nonpositive up to the root. Finally, the transition is enclosed again
at $128$ bits, with radius below $10^{-26}$.

\subsection{The Quadrature Channel}\label{sec:methodquad}

For the quadrature channel, the integrals are radial, with the Rician kernel:
\begin{equation}
i(r)=\frac{r^2}2-\int_0^\infty\rho\,e^{-(\rho^2+r^2)/2}I_0(r\rho)\,\ell(\rho)\,\mathrm{d}\rho\,,
\label{eq:iquad}
\end{equation}
with $\ell(\rho)=\log\big(\sum_km_ke^{-r_k^2/2}I_0(r_k\rho)+p_0+we^{-R^2/2}I_0(R\rho)\big)$. This expression is exact, since
$f_P=(2\pi)^{-1}e^{-\rho^2/2}e^{\ell}$, $\E[\rho^2|X=re]=r^2+2$ and $h(Z)=\log(2\pi)+1$, so that the constants cancel
in~\eqref{eq:i}. The Krawczyk test,
the continuation and the transitions are as above, with the global check in $\tau=r/R$. Three changes are needed.

\emph{Conditions near the origin.} When the origin is a support point, $g(0)=g'(0)=0$, and the sign of $g$ near the
origin cannot be obtained from an enclosure of $g$. We use instead $\psi$: if $\psi<0$ on $[0,\delta]$, then $g<0$ on
$(0,\delta]$. More precisely, with an upper bound $h$ of $H=\psi(0)$ on the ball, obtained from the mean-value form
along the branch, and an upper bound $M$ of $\psi'(r)/r$ on $[0,\delta]$, we have $\psi(r)=H+\int_0^rt\,(\psi'(t)/t)
\,\mathrm{d}t\le h+\max(M,0)\,r^2/2$. The check succeeds if $h+\max(M,0)\,\delta^2/2<0$, or if $h\le0$ and $M<0$,
since then $\psi(r)\le h+Mr^2/2<0$ for $0<r\le\delta$, also when $H=0$ at an opening; on the first range of the
quadrature channel, a direct enclosure of $\psi$ on pieces of $[0,\delta]$ is also combined with this monotonicity
argument. On the last steps before an opening, $h\le0$ follows from the certified root of $H$ and its crossing
direction, not from a sign test on a box that extends beyond the root.
When an inner ring of radius $b$ is close to the origin, we use the concavity of $g$ in $u=r^2$, since
$d^2g/du^2=\psi'(r)/(4r)$: if $\psi'(r)/r<0$ on $[0,d]$, with $d>b$, then $g<0$ on $[0,d]$ except at $b$. The functions
$\psi$ and $\psi'(r)/r$ are integrals of $\ell$ against kernels that involve $I_1(z)/z$ and $I_2(z)/z^2$, with
$z=r\rho$, which we evaluate without divisions through the entire functions
\begin{equation}
\frac{I_1(z)}z=\frac12\,{}_0F_1\Big(;2;\frac{z^2}4\Big)\,,\qquad
\frac{I_2(z)}{z^2}=\frac18\,{}_0F_1\Big(;3;\frac{z^2}4\Big)\,,
\end{equation}
so that balls of $r$ containing $0$ cause no loss of accuracy. Around the other inner radii we use the local concavity
$g''<0$, with $g''(r)=\psi(r)+r^2\,\psi'(r)/r$, and near $R$ the bound $g'(R)>0$.

\emph{Integrals on parameter boxes.} With a mass at the origin and a ring, the change of variable $s=R\rho$ keeps the
radius out of the arguments of the Bessel functions, which are then points whenever $\tau$ is, and ball integrals on
parameter boxes are accurate. With two or more rings, the inner radii and $R$ all enter the arguments of the Bessel
functions of $\ell$, and a direct ball integral does not see the cancellations between its large parameter-dependent
parts. We therefore use the mean-value form
\ifonecol
\begin{equation}
Q(\theta,r)\in Q(\theta_c,r_c)+\partial_rQ(\Theta,\mathcal R)\,(r-r_c)
+\sum_k\partial_{\theta_k}Q(\Theta,\mathcal R)\,(\theta_k-\theta_{c,k})\,,
\end{equation}
\else
\begin{multline}
Q(\theta,r)\in Q(\theta_c,r_c)+\partial_rQ(\Theta,\mathcal R)\,(r-r_c)\\
+\sum_k\partial_{\theta_k}Q(\Theta,\mathcal R)\,(\theta_k-\theta_{c,k})\,,
\end{multline}
\fi
where $\Theta$ and $\mathcal R$ are the parameter box and the ball of $r$, with centers $\theta_c$ and $r_c$, and the
derivatives of the integrals are integrals of the derivatives of the kernels and of the Hessian of $\ell$, each with
its own tail envelope. The center term is a point integral. The range of $Q$ on the box is of first order in its
radii, but, with bounded second derivatives, the enclosure exceeds the exact range only by a term of second order, apart
from the numerical error of the enclosures.

\emph{Evaluation of the Bessel functions.} We evaluate the derivatives of $\ell$ in a normalized form, in which the
exponentially large factors of the rings cancel analytically, and $e^{-z}I_1(z)$ on real balls through
${}_0F_1(;2;z^2/4)$, which is much faster than the generic routine of Arb at high precision.

\subsection{Code and Certificates}

The drivers, the certificates and the verifiers are available at
\url{https://github.com/aleugolini/amplitude-constrained-capacity} (release v1.1). The log of every certificate
begins with the SHA-256 of the sources that produced it. Without rerunning the certificates, the verifiers check
these fingerprints and, for every range, re-prove the start from the preceding certified transition, every link
between consecutive steps, the coverage of the range, and, where the range ends at a transition, the end in the box of
that transition. They also check that point solutions at the first, the last and a few random steps lie in the saved
boxes. For $\bar A_6$ and for $\bar R_3$, $\bar R_4$ and $\bar R_5$, they replay the proof of the transition, and,
for the scalar channel, they compare the derivatives used in the Krawczyk tests with finite differences. Further
verifiers check the feasibility of the parameter segments of Section~\ref{sec:krawczyk}, and the records of the
capacity bounds and of the certified transitions of Section~\ref{sec:beyond}. On a laptop, they take from a few
minutes to three and a half hours per range. They do not re-prove the KKT inequality on every step, which would cost
as much as the certificates (Table~\ref{tab:branches}), so that they expose errors in the bookkeeping and in the
saved files, but not in the drivers, and the fingerprints identify the declared sources without proving that a record
was produced by them. The proof therefore rests on three components: the enclosures of Arb, through python-flint
0.9.0 (FLINT 3.6.0); the tail bounds of Appendix~\ref{app:checks}; and the code that computes the certificates,
about $14600$ lines of Python, whose correctness rests on its review, against the quantities and inequalities listed
in Appendix~\ref{app:checks}. The README of the release maps every certified result to its record and gives the
commands that reproduce it.
\section{Certified Results: Scalar Channel}\label{sec:results}

\begin{theorem}\label{thm:main}
Let $\bar A_1<\dots<\bar A_6$ be the amplitudes in Table~\ref{tab:transitions}. The CAID of the AC-AWGN channel has
\begin{itemize}
\item two mass points, $\{\pm A\}$, for $0<A\le\bar A_1$~\cite{g_dytso_al_poor_shamai_2019_peak_vector_estimation};
\item three mass points, $\{0,\pm A\}$, for $\bar A_1<A\le\bar A_2$;
\item four mass points, $\{\pm a,\pm A\}$, for $\bar A_2<A\le\bar A_3$;
\item five mass points, $\{0,\pm a,\pm A\}$, for $\bar A_3<A\le\bar A_4$;
\item six mass points, $\{\pm b,\pm a,\pm A\}$, for $\bar A_4<A\le\bar A_5$;
\item seven mass points, $\{0,\pm b,\pm a,\pm A\}$, for $\bar A_5<A\le\bar A_6$.
\end{itemize}
In particular, on $(0,\bar A_6]$ the number of mass points increases by one at each transition, and the new points
appear at the origin, either as a new mass point or as the splitting of the mass point at the origin.
\end{theorem}

\begin{proof}
The ternary, four-point, five-point, six-point and seven-point ranges are covered by the continuations of
Section~\ref{sec:method}, and Proposition~\ref{prop:cert} applies to every step. At the appearance thresholds $\bar
A_1$, $\bar A_3$ and $\bar A_5$, where the range is closed, $g(0)=0$ with no mass at the origin, which (F2) allows.
\end{proof}

\begin{corollary}\label{cor:A6}
For $\bar A_6<A\le\bar A_6+4.43\cdot10^{-4}$, the CAID has exactly eight mass points $\{\pm c,\pm b,\pm a,\pm
A\}$, with $c>0$, and $c^2=2.2584874\ldots\,(A-\bar A_6)+O\big((A-\bar A_6)^2\big)$.
\end{corollary}

\begin{proof}
At $\bar A_6$, the seven-point input is the CAID, with a mass $\bar p_0>0$ at the origin, and the transition
certificate gives $g''(0)=0$ and $H'(\bar A_6)>0$ (Table~\ref{tab:constants}). Theorem~\ref{thm:normal}(b) applies,
since its other hypotheses hold by Theorem~\ref{thm:zeros}, and gives the statement near $\bar A_6$, with the
constant of Table~\ref{tab:constants}. The range follows from a continuation of the eight-point branch in $u=c^2$,
which starts at $u=0$ from the certified seven-point input at $\bar A_6$, where the mass $s$ of $\pm c$ is $\bar p_0$.
The continuation covers $u\in[0,10^{-3}]$ in $1264$ steps and ends at $A=6.97940248175666\pm8\cdot10^{-15}$, so that
$A-\bar A_6\ge4.43\cdot10^{-4}$ at the end of the branch.
\end{proof}
Theorem~\ref{thm:normal}(b) gives the eight-point structure only on a neighborhood $(\bar A_6,\bar A_6+\delta)$ of
unspecified size; the continuation makes $\delta$ explicit, and it shows that the CAID just above the certified
range is the one predicted by the normal form. It certifies the support structure, not the accuracy of the leading
term of the normal form, whose remainder is not bounded explicitly.

\begin{table}[t]
\centering
\caption{Certified Transition Amplitudes of the AC-AWGN Channel}
\label{tab:transitions}
\begin{tabular}{@{}lll@{}}
\toprule
& certified enclosure (center, radius) & type\\
\midrule
$\bar A_1$ & $1.66592564127128265633292271255$, $3\cdot10^{-30}$ & $g(0)=0$\\
$\bar A_2$ & $2.90746407185215157977500377126$, $4\cdot10^{-30}$ & $g''(0)=0$\\
$\bar A_3$ & $4.02127532220691232334502554529$, $7\cdot10^{-30}$ & $g(0)=0$\\
$\bar A_4$ & $5.0580752330273935201939228038$, $7\cdot10^{-29}$ & $g''(0)=0$\\
$\bar A_5$ & $6.0398312466669551031053954717$, $8\cdot10^{-29}$ & $g(0)=0$\\
$\bar A_6$ & $6.978959428135654015688052984$, $9\cdot10^{-28}$ & $g''(0)=0$\\
\bottomrule
\end{tabular}
\end{table}

\begin{figure}[t]
\centering
\begin{tikzpicture}
\begin{axis}[width=0.97\columnwidth,height=0.65\columnwidth,xmin=0,xmax=7.1,ymin=-0.15,ymax=7.1,
  xlabel={$A$},ylabel={nonnegative support points},grid=major,grid style={gray!25},
  legend style={at={(0.03,0.97)},anchor=north west,font=\footnotesize}]
\addplot[black,thick,domain=0:6.9789594,samples=2] {x};
\addlegendentry{$A$}
\addplot[blue,thick] table[x=A,y=x]{fig_support_a.dat};
\addlegendentry{$a$}
\addplot[teal,thick] table[x=A,y=x]{fig_support_b.dat};
\addlegendentry{$b$}
\addplot[red,ultra thick] coordinates {(1.6659256,0) (2.9074641,0)};
\addlegendentry{origin in support}
\addplot[red,ultra thick,forget plot] coordinates {(4.0212753,0) (5.0580752,0)};
\addplot[red,ultra thick,forget plot] coordinates {(6.0398312,0) (6.9789594,0)};
\addplot[blue,thick,forget plot] coordinates {(2.9074641,0) (2.907579,0.014142)};
\addplot[teal,thick,forget plot] coordinates {(5.0580752,0) (5.058075,0.000707)};
\foreach \t in {1.6659256,2.9074641,4.0212753,5.0580752,6.0398312,6.9789594}{
  \edef\tmp{\noexpand\draw[dashed,gray] (axis cs:\t,-0.15) -- (axis cs:\t,7.1);}\tmp}
\end{axis}
\end{tikzpicture}
\caption{Nonnegative support points of the CAID of the scalar channel versus the amplitude $A$, from the certified
continuation (the binary range is from~\cite{g_dytso_al_poor_shamai_2019_peak_vector_estimation}): the midpoints
of the certified enclosures, at the midpoints of the steps, at least $0.01$ apart in $A$; the red segments mark the ranges in which the origin is a support point. The dashed lines are the
transitions $\bar A_1,\dots,\bar A_6$.}
\label{fig:support}
\end{figure}
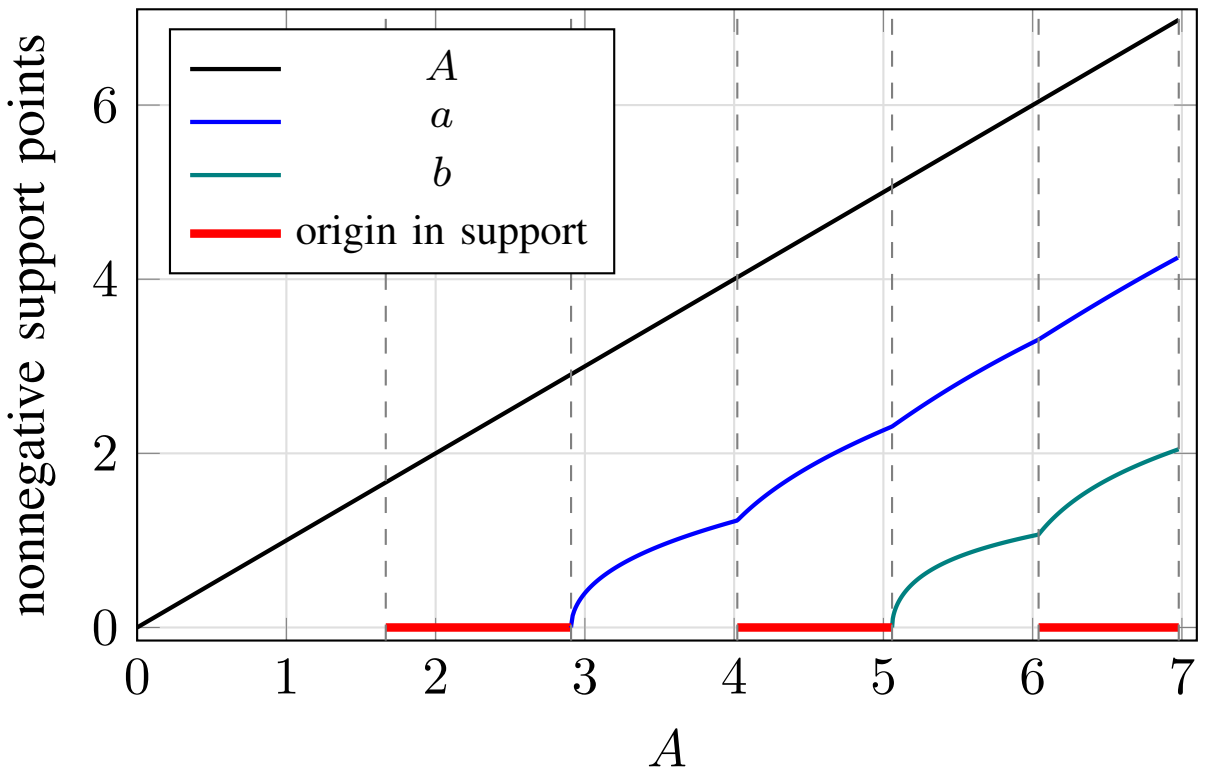

The certified transition amplitudes are reported in Table~\ref{tab:transitions}, and the certified support is shown
in Fig.~\ref{fig:support}. The value of $\bar A_1$ agrees with the characterization
of~\cite{g_dytso_al_poor_shamai_2019_peak_vector_estimation}, and $\bar A_1$, $\bar A_2$ and $\bar A_3$ lie in the
certified enclosures of~\cite[Thms.~1 and~3]{g_liu_xu_xu_2026_certified_support_transitions}, whose widths are
between $6\cdot10^{-9}$ and $10^{-10}$. The second transition is at about $2.9075$, as found numerically
in~\cite{g_barletta_dytso_2026_evolution_of_support}, and not at $2.786$ as reported
in~\cite{g_sharma_shamai_2010_transition_points}. The conditions derived there are nevertheless correct. Solved in
floating point with an accurate quadrature (their Eqs.~(53), (60) and~(61)), they give $1.665925641271$ and
$2.907464071852$, with mass $0.276500985657$ at the origin, in agreement with $\bar A_1$, $\bar A_2$ and the certified
mass to all the digits shown; the discrepancy therefore comes from their numerical evaluation.

At the transitions, the support points and masses are also certified, with radii below $5\cdot10^{-25}$, e.g.,
$a(\bar A_3)\in1.22895590968965109924444947298\pm3\cdot10^{-30}$. The nondegeneracy margins decrease with the
amplitude: $g''(0)\in-0.00028856\pm3.1\cdot10^{-9}$ at $\bar A_5$, about ten times smaller than at $\bar A_3$, and
$g^{(4)}(0)\in-0.00293688\pm6\cdot10^{-9}$ at $\bar A_6$, seven times smaller than at $\bar A_4$. Hence, the Krawczyk
tests on the transition functions succeed only on small balls, of radius $5\cdot10^{-6}$ in $b$ at $\bar A_5$, where
$26$ conditional steps are needed, and $2\cdot10^{-5}$ at $\bar A_6$. The cost of the certificates
(Table~\ref{tab:branches}) grows with the number of mass points, through the number of unknowns, and with the
amplitude, through these margins, with steps down to $3.5\cdot10^{-7}$ in $A$ just below $\bar A_4$.

\section{Certified Results: Quadrature Channel}\label{sec:resultsquad}

For the quadrature channel, we write $R$ for the peak radius, $P/N=R^2/2$ for the peak SNR, and $\bar R_k$ for the
transitions.

\begin{theorem}\label{thm:mainquad}
Let $\bar R_1<\dots<\bar R_5$ be the radii in Table~\ref{tab:transitionsquad}. The CAID of the peak-limited quadrature
Gaussian channel consists of
\begin{itemize}
\item the ring at $R$, for $0<R\le\bar R_1$~\cite{g_dytso_al_poor_shamai_2019_peak_vector_estimation};
\item a mass at the origin and the ring at $R$, for $\bar R_1<R\le\bar R_2$;
\item two rings, of radii $a$ and $R$, for $\bar R_2<R\le\bar R_3$;
\item a mass at the origin and two rings, for $\bar R_3<R\le\bar R_4$;
\item three rings, of radii $b$, $a$ and $R$, for $\bar R_4<R\le\bar R_5$;
\item a mass at the origin and three rings, for $\bar R_5<R\le\bar R_5+5.1\cdot10^{-3}$.
\end{itemize}
At $\bar R_1,\dots,\bar R_5$, the hypotheses of Theorem~\ref{thm:normal} hold, so that the new mass at the origin and
the new ring grow as stated there, with the constants of Table~\ref{tab:constants}.
\end{theorem}

\begin{proof}
On each range, the continuation of Section~\ref{sec:method} proves the KKT conditions of the candidate input, which is
then the CAID by Proposition~\ref{prop:cert}. The last step of each continuation and the Krawczyk test on the
transition function give the hypotheses of Theorem~\ref{thm:normal} at its end point, and
Theorem~\ref{thm:normal} gives the last statement.
\end{proof}

\begin{table}[t]
\centering
\caption{Certified Transition Radii of the Quadrature Channel}
\label{tab:transitionsquad}
\setlength{\tabcolsep}{4pt}
\begin{tabular}{@{}lll@{}}
\toprule
& certified enclosure (center, radius) & $P/N$\\
\midrule
$\bar R_1$ & $2.45338995796959123618948018343$, $3\cdot10^{-30}$ & $4.785$~dB\\
$\bar R_2$ & $3.42034844429983938119006525690$, $3\cdot10^{-30}$ & $7.671$~dB\\
$\bar R_3$ & $4.71665388913034723806955573$, $6\cdot10^{-27}$ & $10.462$~dB\\
$\bar R_4$ & $5.60509384702456373311788959619$, $8\cdot10^{-31}$ & $11.961$~dB\\
$\bar R_5$ & $6.71162153189372253703276400574$, $3\cdot10^{-30}$ & $13.526$~dB\\
\bottomrule
\end{tabular}\\[2pt]
{\footnotesize At $\bar R_1$, $\bar R_3$ and $\bar R_5$ a mass appears at the origin, at $\bar R_2$ and $\bar R_4$
the mass at the origin opens into a ring. $P/N=R^2/2$, with unit noise variance per real dimension.}
\end{table}

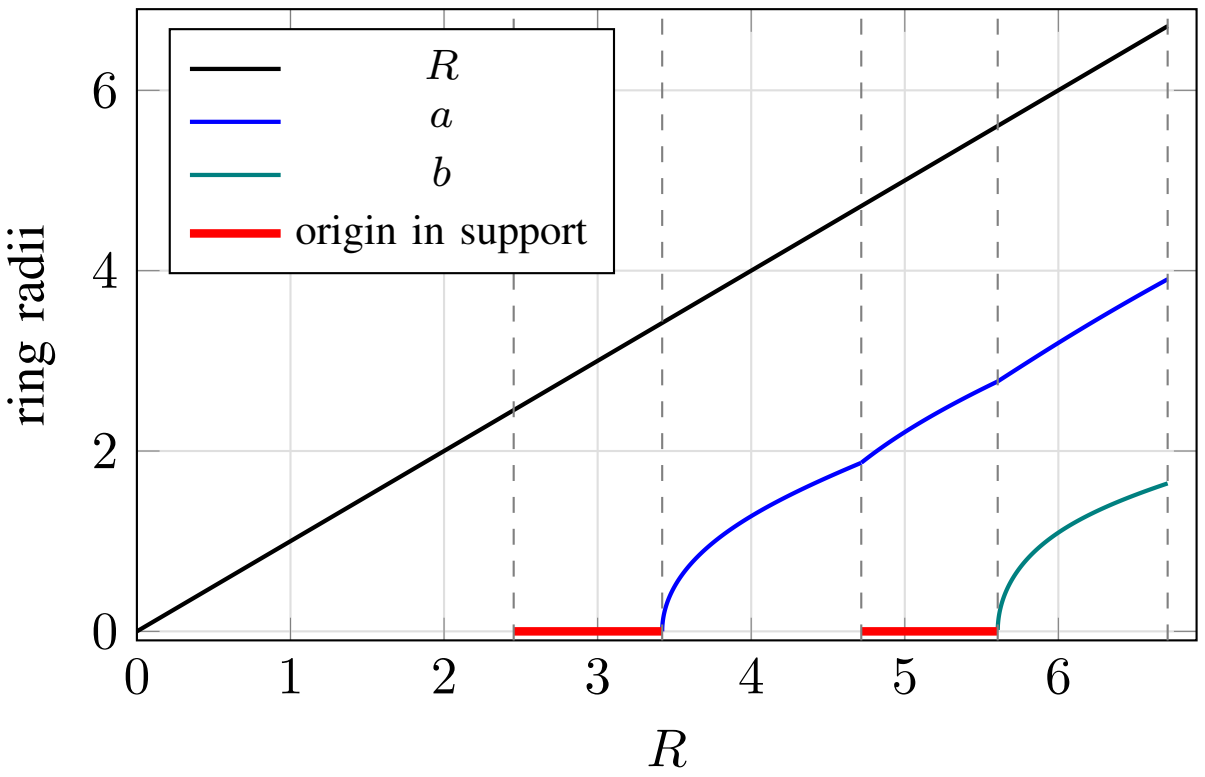
\begin{figure}[t]
\centering
\begin{tikzpicture}
\begin{axis}[width=0.97\columnwidth,height=0.65\columnwidth,xmin=0,xmax=6.9,ymin=-0.1,ymax=6.9,
  xlabel={$R$},ylabel={ring radii},grid=major,grid style={gray!25},
  legend style={at={(0.03,0.97)},anchor=north west,font=\footnotesize}]
\addplot[black,thick,domain=0:6.7116215,samples=2] {x};
\addlegendentry{$R$}
\addplot[blue,thick] table[x=R,y=a]{fig_rings_a.dat};
\addlegendentry{$a$}
\addplot[blue,thick,forget plot] table[x=R,y=a]{fig_rings_a3.dat};
\addplot[blue,thick,forget plot] table[x=R,y=a]{fig_rings_c3r.dat};
\addplot[teal,thick] table[x=R,y=c]{fig_rings_c3r.dat};
\addlegendentry{$b$}
\addplot[red,ultra thick] coordinates {(2.4533900,0) (3.4203484,0)};
\addlegendentry{origin in support}
\addplot[red,ultra thick,forget plot] coordinates {(4.7166539,0) (5.6050938,0)};
\foreach \t in {2.4533900,3.4203484,4.7166539,5.6050938,6.7116215}{
  \edef\tmp{\noexpand\draw[dashed,gray] (axis cs:\t,-0.1) -- (axis cs:\t,6.9);}\tmp}
\end{axis}
\end{tikzpicture}
\caption{Ring radii of the CAID of the quadrature channel versus the peak radius $R$, from the certified
continuation (the midpoints of the certified enclosures of the inner radii, at the midpoints of the steps; the
single-ring range is
from~\cite{g_dytso_al_poor_shamai_2019_peak_vector_estimation}); the red segments mark the ranges in which the origin is a
support point. The dashed lines are the transitions $\bar R_1,\dots,\bar R_5$.}
\label{fig:rings}
\end{figure}

The last range is certified by a continuation in $p_0$, from $0$ to $3\cdot10^{-4}$ in $24$ steps, which starts from the
certified three-ring input at $\bar R_5$ and ends at $R=6.71673045969790\pm4\cdot10^{-15}$, about $5.11\cdot10^{-3}$
above $\bar R_5$; as for Corollary~\ref{cor:A6}, it makes explicit the neighborhood of $\bar R_5$ in which
Theorem~\ref{thm:normal}(a) holds. The
single-ring threshold is characterized in~\cite[Thms.~2 and~4]{g_dytso_al_poor_shamai_2019_peak_vector_estimation}
as the root of $G_0(R)=i(0)-i(R)$ for the single ring, and a Krawczyk test on $G_0$ gives the enclosure in
Table~\ref{tab:transitionsquad}. On $(\bar R_1,\bar R_2]$, the root $p_0(R)$ of $G_0(R,p_0)=0$ is unique, since
$G_0=\partial I/\partial p_0$ and the mutual information is strictly concave, and the continuation has $p_0$ as the
only unknown; at $\bar R_2$, where $H$ vanishes, $p_0\in0.092024751812051650264\pm5\cdot10^{-22}$. The two-ring branch
starts at $a=0$, where the system reduces to the one that defines $\bar R_2$, and the branches end at $\bar R_3$ and
$\bar R_4$ with a single conditional step, since the derivatives of the transition functions are bounded away from
zero on the Krawczyk balls.

Above $\bar R_4$, the new radius grows as $b^2\approx3.739\,(R-\bar R_4)$, and we use $u=b^2$ as the parameter up
to $0.01$, then $b$ up to $1.1$, and finally $R$: with $b$ as the parameter, the derivative of the system with respect
to $R$ is a difference of nearly cancelling terms. The KKT inequality on $[0,b)$ is proved by the concavity of $g$ in
$u$ (Section~\ref{sec:methodquad}) or, when it fails, by an upper bound of $g(0)$ along the branch and the local
concavity around $b$. The range ends at $\bar R_5$, where a new mass appears at the origin, with
$g''(0)\in-0.0021788923\pm3\cdot10^{-11}$.

The transitions are shown in Fig.~\ref{fig:rings}. The values $\bar R_1$ and $\bar R_2$ lie in the certified
enclosures of~\cite[Thm.~4]{g_liu_xu_xu_2026_certified_support_transitions}, whose widths are $6\cdot10^{-9}$ and
$10^{-10}$, and $\bar R_3$ agrees with the floating-point value $4.72$ reported there. The cost per step of the certificates
(Table~\ref{tab:branches}) grows by a factor of three to eight with each new support structure, against at most
about three in the scalar channel, since each step requires a few hundred rigorous integrals of products of Bessel
functions.

\section{Constants of the Transitions}\label{sec:constants}

\begin{table*}[t]
\centering
\caption{Certified Constants at the Transitions ($b$ Is the Radius of the New Pair or Ring; the Digits Shown Are a
Truncation Common to All the Points of the Enclosure)}
\label{tab:constants}
\setlength{\tabcolsep}{4pt}
\begin{adjustbox}{max width=\textwidth}
\begin{tabular}{@{}llllll@{}}
\toprule
& $G_0'$ or $H'$ & $\sigma_0$ or $\sigma_u$ & $p_0'$ or $(b^2)'$ & jump $J$ of $C''$ & $C'(\bar A)$\\
\midrule
\multicolumn{6}{@{}l}{\emph{Scalar channel}}\\
$\bar A_1$ & $0.72299623002723681$ & $1.2864030458738945902$ & $0.56202932070646834$ & $0.40634508003554543$ & $0.23741455890224032$\\
$\bar A_2$ & $0.33783369044646896$ & $0.19444681528369980$ & $1.7374092239750304$ & $0.081146869164209136$ & $0.19768283726851883$\\
$\bar A_3$ & $0.034293877204126144$ & $0.052671055239017834$ & $0.65109531313741014$ & $0.022328582716916403$ & $0.16471050914080953$\\
$\bar A_4$ & $0.044331854186151287$ & $0.021442274844864766$ & $2.0674977122013885$ & $0.0073414908641772064$ & $0.14137405511439843$\\
$\bar A_5$ & $0.0043305177329366036$ & $0.006902597850671228$ & $0.62737505887228985$ & $0.0027168588176485969$ & $0.12435268534736739$\\
$\bar A_6$ & $0.0086021145784917900$ & $0.0038087945798375947$ & $2.2584874028198654$ & $0.0010961665491211631$ & $0.11142068874848880$\\
\midrule
\multicolumn{6}{@{}l}{\emph{Quadrature channel}}\\
$\bar R_1$ & $0.9756192086965961251$ & $5.251910792950454910$ & $0.1857646192327090141$ & $0.1812355308196400499$ & $0.45141251559788082$\\
$\bar R_2$ & $0.390958983960715725$ & $0.124875642252488472$ & $3.13078657221420495$ & $0.0563195685365106196$ & $0.3716445066239377$\\
$\bar R_3$ & $0.1377629441328320722$ & $1.488222280851204069$ & $0.09256879560628344900$ & $0.01275254981755197778$ & $0.3004630371232336443$\\
$\bar R_4$ & $0.07950781387582353870$ & $0.02126211922424841417$ & $3.739411534535501006$ & $0.005109708880717885534$ & $0.2649252581009478609$\\
$\bar R_5$ & $0.02873091970975878897$ & $0.4837715836089034787$ & $0.0593894322924634394$ & $0.001706313010802922930$ & $0.2309474691149820124$\\
\bottomrule
\end{tabular}
\end{adjustbox}\\[2pt]
{\footnotesize At the appearances ($\bar A_1$, $\bar A_3$, $\bar A_5$, $\bar R_1$, $\bar R_3$, $\bar R_5$), the
columns are $G_0'$, $\sigma_0$, $p_0'$ (Theorem~\ref{thm:normal}(a)); at the openings ($\bar A_2$, $\bar A_4$, $\bar
A_6$, $\bar R_2$, $\bar R_4$), $H'$, $\sigma_u$, $(b^2)'$ (Theorem~\ref{thm:normal}(b)). For the quadrature channel,
the last column is $C'(\bar R)$. The information quantities $G_0'$, $H'$, $\sigma_0$, $\sigma_u$, $J$ and $C'$ are in
nats; $p_0'$ and $(b^2)'$ do not depend on the unit.}
\end{table*}

\ifonecol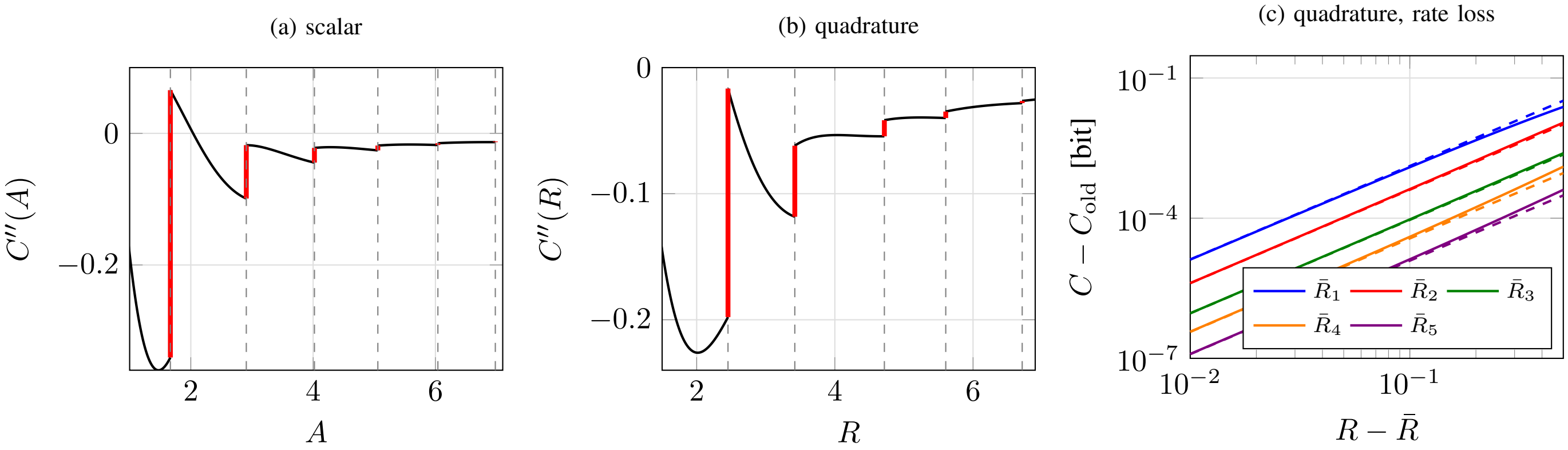
\begin{figure*}[!tbp]\else\begin{figure*}[t]\fi
\centering
\ifonecol\def\cppw{0.47\textwidth}\def\cpph{0.36\textwidth}\else\def\cppw{0.325\textwidth}\def\cpph{0.28\textwidth}\fi
\begin{tikzpicture}
\begin{axis}[width=\cppw,height=\cpph,xmin=1,xmax=7.1,ymin=-0.36,ymax=0.1,
  xlabel={$A$},ylabel={$C''(A)$},grid=major,grid style={gray!25},title={(a) scalar},title style={font=\footnotesize}]
\addplot[black,thick] table[x=A,y=Cpp,empty line=jump]{fig_cpp.dat};
\addplot[red,ultra thick] table[x=A,y=y,empty line=jump]{fig_jumps.dat};
\foreach \t in {1.6659256,2.9074641,4.0212753,5.0580752,6.0398312,6.9789594}{
  \edef\tmp{\noexpand\draw[dashed,gray] (axis cs:\t,-0.36) -- (axis cs:\t,0.1);}\tmp}
\end{axis}
\end{tikzpicture}\hfill
\begin{tikzpicture}
\begin{axis}[width=\cppw,height=\cpph,xmin=1.5,xmax=6.9,ymin=-0.24,ymax=0,
  xlabel={$R$},ylabel={$C''(R)$},grid=major,grid style={gray!25},title={(b) quadrature},title style={font=\footnotesize}]
\foreach \t in {2.4533900,3.4203484,4.7166539,5.6050938,6.7116215}{
  \edef\tmp{\noexpand\draw[dashed,gray] (axis cs:\t,-0.24) -- (axis cs:\t,0);}\tmp}
\addplot[black,thick] table[x=R,y=Cpp]{fig_cpp_quad.dat};
\addplot[red,ultra thick] table[x=R,y=y]{fig_jumps_quad.dat};
\end{axis}
\end{tikzpicture}\ifonecol\par\medskip\else\hfill\fi
\begin{tikzpicture}
\begin{loglogaxis}[width=\cppw,height=\cpph,xmin=0.01,xmax=0.5,ymin=1e-7,ymax=0.3,
  xlabel={$R-\bar R$},ylabel={$C-C_{\rm old}$ [bit]},grid=major,grid style={gray!25},title={(c) quadrature, rate loss},
  title style={font=\footnotesize},legend columns=3,legend style={font=\scriptsize,at={(0.97,0.03)},anchor=south east}]
\addplot[blue,thick] table[x=dR,y=L2]{fig_loss_quad.dat};\addlegendentry{$\bar R_1$}
\addplot[red,thick] table[x=dR,y=L3]{fig_loss_quad.dat};\addlegendentry{$\bar R_2$}
\addplot[green!50!black,thick] table[x=dR,y=L4]{fig_loss_quad.dat};\addlegendentry{$\bar R_3$}
\addplot[orange,thick] table[x=dR,y=L5]{fig_loss_quad.dat};\addlegendentry{$\bar R_4$}
\addplot[violet,thick] table[x=dR,y=L6]{fig_loss_quad.dat};\addlegendentry{$\bar R_5$}
\addplot[blue,thick,dashed,forget plot] table[x=dR,y=T2]{fig_loss_quad.dat};
\addplot[red,thick,dashed,forget plot] table[x=dR,y=T3]{fig_loss_quad.dat};
\addplot[green!50!black,thick,dashed,forget plot] table[x=dR,y=T4]{fig_loss_quad.dat};
\addplot[orange,thick,dashed,forget plot] table[x=dR,y=T5]{fig_loss_quad.dat};
\addplot[violet,thick,dashed,forget plot] table[x=dR,y=T6]{fig_loss_quad.dat};
\end{loglogaxis}
\end{tikzpicture}
\caption{(a), (b) Second derivative of the capacity, by finite differences of $C'=\mathrm{mmse}/A$ at the certified
inputs (scalar) and of $C'=w\,g'(R)$ along the floating-point continuation of Section~\ref{sec:beyond}
(quadrature), separately on each range, in nats, with the certified jumps of Table~\ref{tab:constants} (red) drawn
from the left limit of $C''$, extrapolated from the finite differences on the preceding range; the dashed lines are
the transitions. (c) Rate loss of the input that retains the support structure that precedes the transition, with
its parameters reoptimized (solid), and its leading term $J(R-\bar R)^2/(2\log2)$ in bits, with $J$ in nats, from
Corollary~\ref{cor:jump} (dashed). The curves and the one-sided levels of $C''$ are numerical estimates; only the
jumps are certified.}
\label{fig:cpp}
\end{figure*}

The constants of Theorems~\ref{thm:normal}--\ref{thm:slope} and Corollary~\ref{cor:jump} are integrals of the same
kind as those of the KKT conditions, and we enclose them with the same tools at the certified transition inputs, at
$128$ bits: the Gram integrals with an explicit tail bound, the derivatives of $g$ with the code of the certificates,
the reduced derivative of the transition function, and the negative definiteness of the extended Hessian by the
signs of the pivots of its $LDL^T$ factorization. At $\bar R_4$, the reduction to the opening direction involves a
three-by-three Schur complement, and at $\bar R_5$ the reduction to the mass at the origin a four-by-four one; there, we also
compute the reduced derivative of $G_0$ along the branch, as a check, and the two enclosures overlap.
Table~\ref{tab:constants} reports the results; the precision at $\bar R_2$ is limited by the enclosure of the mass at
the origin.

In both channels, the slopes of the new variables are of order one, although the transversality constants $G_0'$
and $H'$ decrease by one to two orders of magnitude from the first to the last certified transition, since the
constants $\sigma$ decrease at a similar rate. The rings open faster than the pairs of the scalar channel, with
$(b^2)'$ of $3.1$ and $3.7$ against $1.7$ to $2.3$, with the same noise variance per real dimension, while the new
masses at the origin grow more slowly. At the openings, $\sigma_u$ is four to eight times larger than its lower bound
$-g^{(4)}(0)/6$ in the scalar channel, and $2.3$ and $3.3$ times in the quadrature channel, so that the bound $b^2\lesssim6H'(\bar A)(A-\bar A)/|g^{(4)}(0)|$ is not
tight. The jumps of $C''$ decrease by about two orders of magnitude over the certified ranges, which explains why the
capacity curves look smooth across the transitions. Fig.~\ref{fig:cpp}(a) and~(b) show $C''$ computed by a different
route, by finite differences of $C'$: the jumps of Table~\ref{tab:constants} match the discontinuities of the curves,
and the right limits they predict agree with the curves to within $2\cdot10^{-4}$ (scalar) and $10^{-4}$
(quadrature). Just above $\bar A_1$, $C''$ is positive, i.e., the capacity of the scalar channel is locally convex in
$A$. In Fig.~\ref{fig:cpp}(c), the old branch of the quadrature channel is continued above each transition by the
Newton method, and the rate loss $C-C_{\rm old}$ agrees with the leading term of~\eqref{eq:loss} within $10\%$ up to
$R-\bar R=0.1$, and within a factor $1.4$ up to $0.5$. For example, an input that keeps the two rings and the mass at
the origin above $\bar R_4$, instead of opening a third ring, loses $4\cdot10^{-5}$~bit at $R=\bar R_4+0.1$ and
$1.3\cdot10^{-3}$~bit at $R=\bar R_4+0.5$, $0.74$~dB above the transition.

At the first transitions, our constants lie in the enclosures
of~\cite[Thms.~2--4]{g_liu_xu_xu_2026_certified_support_transitions}, which use the squared radius as the variable
and natural logarithms, with the rate-loss constants also given in bits: there, the slope of the transition function
and the Schur complement at an opening are $H'/2$ and $\sigma_u/2$, the slopes of the new variables are $p_0'$ and
$(b^2)'$, and the rate-loss constants are $J/2$ in nats, i.e., $J/(2\log2)$ in bits.
For example, at $\bar A_2$, $H'/2=0.16891684522\ldots$ and $(b^2)'=1.73740922397\ldots$ lie in their enclosures
$[0.1689168,0.1689169]$ and $[1.7374087,1.7374097]$. Our enclosures are narrower by about ten orders of magnitude.

At $\bar A_1$, all the constants are one-dimensional integrals, which gives a check that does not need the
certification code. The CAID is binary, so that $\theta$ is empty and $\sigma_0=\Gamma_{00}$ attains its upper bound in
Theorem~\ref{thm:normal}(a). With $f=e_A$, we have $i(x)=\frac{x^2+A^2}2-\E[\log\cosh(A(x+Z))]$, so that
\begin{gather}
G_0(A)=\E[\log\cosh(A^2+AZ)]-\E[\log\cosh(AZ)]-\frac{A^2}2\,,\nonumber\\
G_0'(A)=A\big(\E[\tanh(A^2+AZ)]-\E[\mathrm{sech}^2(AZ)]\big)\,,\nonumber\\
\sigma_0=e^{A^2/2}\,\E[\mathrm{sech}(AZ)]-1\,,
\end{gather}
where $G_0'$ follows from Stein's lemma and the identity $\E[\tanh(A^2+AZ)]=\E[\tanh^2(A^2+AZ)]$. Moreover, $C'(\bar
A_1)=\bar A_1\big(1-\E[\tanh(\bar A_1^2+\bar A_1Z)]\big)$, and $g''(0)<0$ reads $\bar A_1^2\,\E[\mathrm{sech}^2(\bar
A_1Z)]>1$, with $g''(0)\approx-0.1753$. Evaluated with a standard quadrature at $40$ digits, the root of $G_0$ and
these integrals reproduce $\bar A_1$ and the first row of Table~\ref{tab:constants} to all the digits shown.

\section{Beyond the Certified Ranges}\label{sec:beyond}

\begin{table}[t]
\centering
\caption{Floating-Point Transition Amplitudes of the Scalar Channel Beyond $\bar A_6$ (Not Certified)}
\label{tab:float}
\setlength{\tabcolsep}{4pt}
\begin{tabular}{@{}lllll@{}}
\toprule
& $A$ & type & slope & normal form\\
\midrule
$\hat A_{7}$ & $7.8834799$ & $g(0)=0$ & $7.9\cdot10^{-4}$ & $g''(0)\approx-3.9\cdot10^{-5}$\\
$\hat A_{8}$ & $8.7590078$ & $g''(0)=0$ & $2.1\cdot10^{-3}$ & $g''''(0)\approx-5.5\cdot10^{-4}$\\
$\hat A_{9}$ & $9.6096906$ & $g(0)=0$ & $1.8\cdot10^{-4}$ & $g''(0)\approx-7.1\cdot10^{-6}$\\
$\hat A_{10}$ & $10.4387115$ & $g''(0)=0$ & $5.7\cdot10^{-4}$ & $g''''(0)\approx-1.2\cdot10^{-4}$\\
$\hat A_{11}$ & $11.2485854$ & $g(0)=0$ & $4.6\cdot10^{-5}$ & $g''(0)\approx-1.6\cdot10^{-6}$\\
$\hat A_{12}$ & $12.0413454$ & $g''(0)=0$ & $1.7\cdot10^{-4}$ & $g''''(0)\approx-3.3\cdot10^{-5}$\\
$\hat A_{13}$ & $12.8186661$ & $g(0)=0$ & $1.3\cdot10^{-5}$ & $g''(0)\approx-4.0\cdot10^{-7}$\\
$\hat A_{14}$ & $13.5819483$ & $g''(0)=0$ & $5.7\cdot10^{-5}$ & $g''''(0)\approx-9.5\cdot10^{-6}$\\
$\hat A_{15}$ & $14.3323798$ & $g(0)=0$ & $4.3\cdot10^{-6}$ & $g''(0)\approx-1.1\cdot10^{-7}$\\
$\hat A_{16}$ & $15.0709786$ & $g''(0)=0$ & $2.0\cdot10^{-5}$ & $g''''(0)\approx-3.0\cdot10^{-6}$\\
$\hat A_{17}$ & $15.7986265$ & $g(0)=0$ & $1.5\cdot10^{-6}$ & $g''(0)\approx-3.4\cdot10^{-8}$\\
$\hat A_{18}$ & $16.5160934$ & $g''(0)=0$ & $7.6\cdot10^{-6}$ & $g''''(0)\approx-1.0\cdot10^{-6}$\\
$\hat A_{19}$ & $17.2240571$ & $g(0)=0$ & $5.3\cdot10^{-7}$ & $g''(0)\approx-1.1\cdot10^{-8}$\\
$\hat A_{20}$ & $17.9231181$ & $g''(0)=0$ & $3.0\cdot10^{-6}$ & $g''''(0)\approx-3.7\cdot10^{-7}$\\
\bottomrule
\end{tabular}\\[2pt]
{\footnotesize Slope: derivative of the transition function, $g(0)$ or $g''(0)$, along the branch at the root. An
error $\epsilon$ in the transition function moves the root by about $\epsilon$ divided by the slope. The values are
rounded to seven decimals, which do not change with the quadrature order and the Newton tolerance (see the text).}
\end{table}

\begin{table}[t]
\centering
\caption{Certified Capacity of the AC-AWGN Channel (Bits)}
\label{tab:capacity}
\footnotesize
\setlength{\tabcolsep}{3pt}
\begin{tabular}{@{}lrl@{\hspace{10pt}}lrl@{}}
\toprule
$A$ & $K$ & $C(A)$ & $A$ & $K$ & $C(A)$\\
\midrule
$0.5$ & $2$ & $0.1607472198$ & $9.0020078$ & $10$ & $2.4113908006$\\
$1$ & $2$ & $0.4859441541$ & $10.0046906$ & $11$ & $2.5373242354$\\
$2.0009256$ & $3$ & $0.9422238411$ & $11.0017115$ & $12$ & $2.6525131484$\\
$3.0004641$ & $4$ & $1.2716664412$ & $12.0035854$ & $13$ & $2.7596810926$\\
$4.0004641$ & $4$ & $1.5358384752$ & $13.0036661$ & $15$ & $2.8592629920$\\
$4.9962753$ & $5$ & $1.7576337701$ & $14.0049483$ & $16$ & $2.9525213286$\\
$6.0010752$ & $6$ & $1.9514507565$ & $14.9973798$ & $17$ & $3.0393641342$\\
$7.0019594$ & $8$ & $2.1216686313$ & $16.0036265$ & $19$ & $3.1223829458$\\
$7.9984799$ & $9$ & $2.2732827911$ & $16.9990934$ & $20$ & $3.2000646173$\\
& & & $17.9861181$ & $22$ & $3.2731668277$\\
\bottomrule
\end{tabular}\\[2pt]
{\footnotesize The amplitude of each row is the binary64 number nearest to the decimal shown, which is also
recorded exactly in the released certificates. All the digits of
$C(A)$ are certified, from the enclosures $I(P)\le C(A)\le I(P)+10^{-12}$ nats: both ends of the enclosure, in bits,
round to the ten decimals shown.
$K$: number of mass points of the CAID, certified at every listed amplitude.}
\end{table}

\begin{table}[t]
\centering
\caption{Transition Radii of the Quadrature Channel Beyond $\bar R_5$, Certified One by One}
\label{tab:floatquad}
\footnotesize
\setlength{\tabcolsep}{3pt}
\begin{tabular}{@{}llll@{\hspace{8pt}}llll@{}}
\toprule
& $R$ & dB & $E'$ & & $R$ & dB & $E'$\\
\midrule
$\hat R_{6}$ & $7.5453$ & $14.54$ & $2.1\cdot10^{-2}$ & $\hat R_{21}$ & $19.2901$ & $22.70$ & $5.8\cdot10^{-6}$\\
$\hat R_{7}$ & $8.5468$ & $15.63$ & $7.3\cdot10^{-3}$ & $\hat R_{22}$ & $19.9376$ & $22.98$ & $9.5\cdot10^{-6}$\\
$\hat R_{8}$ & $9.3395$ & $16.40$ & $6.3\cdot10^{-3}$ & $\hat R_{23}$ & $20.6522$ & $23.29$ & $2.5\cdot10^{-6}$\\
$\hat R_{9}$ & $10.2704$ & $17.22$ & $2.1\cdot10^{-3}$ & $\hat R_{24}$ & $21.2876$ & $23.55$ & $4.4\cdot10^{-6}$\\
$\hat R_{10}$ & $11.0308$ & $17.84$ & $2.1\cdot10^{-3}$ & $\hat R_{25}$ & $21.9860$ & $23.83$ & $1.1\cdot10^{-6}$\\
$\hat R_{11}$ & $11.9095$ & $18.51$ & $6.8\cdot10^{-4}$ & $\hat R_{26}$ & $22.6105$ & $24.08$ & $2.1\cdot10^{-6}$\\
$\hat R_{12}$ & $12.6435$ & $19.03$ & $7.5\cdot10^{-4}$ & $\hat R_{27}$ & $23.2944$ & $24.33$ & $5.3\cdot10^{-7}$\\
$\hat R_{13}$ & $13.4814$ & $19.58$ & $2.4\cdot10^{-4}$ & $\hat R_{28}$ & $23.9088$ & $24.56$ & $1.0\cdot10^{-6}$\\
$\hat R_{14}$ & $14.1931$ & $20.03$ & $2.9\cdot10^{-4}$ & $\hat R_{29}$ & $24.5795$ & $24.80$ & $2.5\cdot10^{-7}$\\
$\hat R_{15}$ & $14.9979$ & $20.51$ & $8.7\cdot10^{-5}$ & $\hat R_{30}$ & $25.1846$ & $25.01$ & $5.0\cdot10^{-7}$\\
$\hat R_{16}$ & $15.6904$ & $20.90$ & $1.2\cdot10^{-4}$ & $\hat R_{31}$ & $25.8432$ & $25.24$ & $1.2\cdot10^{-7}$\\
$\hat R_{17}$ & $16.4674$ & $21.32$ & $3.4\cdot10^{-5}$ & $\hat R_{32}$ & $26.4398$ & $25.43$ & $2.5\cdot10^{-7}$\\
$\hat R_{18}$ & $17.1431$ & $21.67$ & $4.9\cdot10^{-5}$ & $\hat R_{33}$ & $27.0873$ & $25.65$ & $6.0\cdot10^{-8}$\\
$\hat R_{19}$ & $17.8965$ & $22.05$ & $1.4\cdot10^{-5}$ & $\hat R_{34}$ & $27.6758$ & $25.83$ & $1.3\cdot10^{-7}$\\
$\hat R_{20}$ & $18.5573$ & $22.36$ & $2.1\cdot10^{-5}$ &  &  &  & \\
\bottomrule
\end{tabular}\\[2pt]
{\footnotesize dB: $P/N$. At odd indices a mass appears at the origin, at even indices it opens into a ring;
$E'$ is $G_0'$ or $H'$, in $R$. Every digit is certified.}
\end{table}

Beyond the certified ranges, we have continued the branches in floating point. The KKT function and its derivatives
are computed in double precision, with a fixed Gauss-Hermite rule of $160$ nodes for the scalar channel, and a damped
Newton method, with a finite-difference Jacobian and a residual below $10^{-12}$, solves the stationarity system on a
grid of step $0.01$ in the peak amplitude. After each transition, the branch is
restarted from a solution in which the new mass, or the squared radius of the new sphere, is fixed. Since the support
structure is fixed inside the solver, no point can appear or disappear there. At every point of the grid, the KKT
inequality is checked on $1000$ points in $[0,A]$ outside the neighborhoods of the support radii; in these
neighborhoods, we check instead $g''<0$ at the inner radii, $g'(A)>0$, and $G_0<0$, or $H<0$ when the origin is a
support point. When one of these conditions fails, the transition is located as the root of the corresponding
transition function, and its transversality condition is checked. A new sphere appearing at an interior local
maximum of $g$ would generally be detected at the resolution of this grid. This computation is not a proof, but it
reproduces $\bar A_1,\dots,\bar A_6$ and $\bar R_1,\dots,\bar R_5$ to ten decimals. Beyond them, the slopes of the
transition functions decrease to about $10^{-6}$ (Table~\ref{tab:float}), and an error in the transition function is
amplified accordingly. To measure this, we have located $\hat A_7,\dots,\hat A_{20}$ again with $160$, $240$ and $320$
Gauss-Hermite nodes, and with the Newton tolerance raised to $10^{-10}$: the roots change by less than $10^{-10}$ up
to $\hat A_{12}$ and by at most $6\cdot10^{-9}$ up to $\hat A_{20}$, so that the seven decimals of
Table~\ref{tab:float} are the same in all these computations. This is a measure of the numerical error, not a
bound.

\emph{Certified capacity and support at single amplitudes.} The capacity is accurate even where the support is hard
to compute: for any input $P$, $C\le I(P)+\max g$~\cite{lapidoth_moser_2003_duality}, where the maximum is over the
peak constraint, and we bound this maximum in ball arithmetic. On a cell, $g$ is enclosed by its Taylor polynomial of
degree $9$ at the nearer end, whose coefficients are integrals of the Hermite polynomials (scalar) or of the Rician
kernel and its derivatives (quadrature) against $\log f_P$, plus a remainder. The remainder is bounded through the
conditional variance $V$, given $Y$, of the component of $X$ along the evaluation point, with $0\le V\le A^2$:
since $g^{(k)}(x)=\mathbb 1\{k=2\}-\E_x[V\,\He_{k-2}(Z_e)]$ for $k\ge2$, with the input $P$ fixed, where $Z_e$ is the component of the noise along that
direction, the Cauchy-Schwarz inequality and the bound $|d\E_x[V]/dx|\le A\sqrt{\E_x[V]}$ give, at distance at most
$s$ from the node $c$,
\begin{equation*}
|R_9(s)|\le A\Big(\sqrt{1-g''(c)}+\frac{A|s|}2\Big)\sqrt{8!}\,\frac{|s|^{10}}{10!}\,,
\end{equation*}
and the cells are halved until the bound is below $10^{-12}$~nats. The computed input $P$ is an explicit distribution; only
the way it was found is floating point. This proves $I(P)\le C\le I(P)+10^{-12}$~nats at $71$ amplitudes of the
scalar channel from $0.5$ to $17.99$, with $I(P)$ itself enclosed to $10^{-26}$~nats, and at $44$ values of the SNR
of the quadrature channel from $4$ to $25.5$~dB, with $I(P)$ enclosed to $10^{-20}$~nats. This bound certifies the
capacity but not the support, which needs the separate argument below. The records of these bounds
are part of the released certificates, and Table~\ref{tab:capacity} reports some of the values of the scalar
channel.
Moreover, at each of these amplitudes, we certify the support of the CAID. We enclose a root of the stationarity
system near the computed input by a point Krawczyk test, and we prove that the KKT function of the input at this root
is negative on $[0,A]$ outside its support radii: on the cells between them, by a branch-and-bound with Taylor forms
of $g$, and near them, by $g''<0$ around the inner radii and the origin, when it is one of them, and by $g'(A)>0$ near
the peak amplitude. By (F2) and the uniqueness of the CAID, this input is $P_A$, so that the number of mass points or
rings is certified at all these amplitudes, e.g., $22$ mass points at $A=17.99$ and $17$ rings at $25.5$~dB, although
the transitions between them are not.

\emph{Certified transitions of the quadrature channel.} We also certify, one by one, the transitions $\hat
R_6,\dots,\hat R_{34}$ found by the continuation (Table~\ref{tab:floatquad}). To the stationarity system $F$ of the
branch before the transition, in the radii and masses $z$, we add the radius $R$ as an unknown and the transition
equation $E=0$, with $E=G_0$ at an appearance and $E=H$ at an opening, and we enclose a root of this system by a point
Krawczyk test. We prove the KKT inequality for the input at the root as above, with $R$ in a ball, and with $g''<0$
near the origin at an appearance and $g''''<0$ at an opening, which are also the conditions of
Theorem~\ref{thm:normal}. Finally, we enclose $E'=\partial_RE+\nabla_zE\cdot\dot z$, where $\dot z$ solves
$F_z\dot z=-F_R$, by a verified linear solve. Hence each $\hat R_k$ is a transition of the CAID, of the type found
numerically, and it is forward transversal, so that the normal form of Theorem~\ref{thm:normal} holds there. At
$128$ bits up to $\hat R_9$ and $192$ bits beyond, the enclosures of $E'$ have relative radii below $4\cdot10^{-4}$,
and a certificate costs at most about
$80$ core-hours, at $\hat R_{34}$. The same computation at $\bar R_1,\dots,\bar R_5$
gives enclosures of $G_0'$ and $H'$ that overlap those of Table~\ref{tab:constants}. The certificates do not exclude
further transitions between consecutive $\hat R_k$, which would need the continuation of
Section~\ref{sec:method} on the ranges between them, and they say nothing beyond $\hat R_{34}$.

\emph{Scalar channel.} The transitions, denoted by $\hat A_7,\hat A_8,\dots$ and reported in Table~\ref{tab:float},
keep alternating between the appearance of a point at the origin and the splitting of the mass at the origin, as
proved for all the transitions in~\cite{g_fan_zou_gao_wang_2026_support_transitions_counting_law}, up to $\hat
A_{20}\approx17.923$, where the computed input goes from $21$ to $22$ mass points. The gaps between consecutive
transitions decrease slowly, from $0.982$ between $\bar A_4$ and $\bar A_5$ to $0.699$ between $\hat A_{19}$ and $\hat
A_{20}$, so that the number of mass points grows faster than linearly on this range, from about one to about $1.4$
per unit of amplitude. This is consistent with the asymptotic law
$K(A)\sim0.4002\,A^{4/3}$~\cite{g_li_2026_support_asymptotics_heat_flow,g_fan_zou_gao_wang_2026_support_transitions_counting_law}:
at the certified amplitudes of Table~\ref{tab:capacity}, $K(A)$ exceeds $0.4002\,A^{4/3}$ by $1.4$ to $3.2$, e.g., $22$
against $18.9$ at $A=17.99$, a correction of lower order that a range of this length cannot resolve. However, the
margins decrease much faster: from one transition of a kind to the next, the derivative of the transition function
at the root decreases by a factor between $2.5$ and $5.5$, and the normal-form coefficient, i.e., $g''(0)$ at the
appearances and $g''''(0)$ at the splittings, by a factor between $2.5$ and $7.4$. Since the step widths of the continuation are limited by these margins, the cost of the certificates is
expected to grow faster than in Table~\ref{tab:branches}, which is why we stop the certified range at $\bar
A_6$.

\emph{Quadrature channel.} The floating-point continuation, started from the single ring at $R=2$, finds $34$
transitions up to $R=27.68$, i.e., $25.83$~dB, the first five of which are $\bar R_1,\dots,\bar R_5$, and the others,
certified one by one as described above, are reported in Table~\ref{tab:floatquad}. They are of the two types of the certified range, and they alternate: a mass
appears at the origin, then it opens into a ring, which moves outward, until a new mass appears at the origin. Hence,
in agreement with Corollary~\ref{cor:origin}, every additional ring is generated at the origin, and, numerically, no
mass vanishes from the origin and no ring closes into it, so that the computed input has $k+1$ support radii between
$\hat R_{2k-1}$ and $\hat R_{2k+1}$, the origin included. Above $\bar R_5$, this is a prediction of the continuation:
the certificates establish the CAID only at the transitions themselves, not on the ranges between them. The distance between consecutive appearances decreases
slowly, from $2.26$ between $\bar R_1$ and $\bar R_3$ to $1.24$ between $\hat R_{31}$ and $\hat R_{33}$, so that the
number of support radii grows faster than linearly on the computed range, from about $0.44$ to about $0.81$ per unit
of $R$. On this range, the growth is compatible with the order $R^{4/3}$ of the
scalar channel, but it cannot be told apart from a linear growth with a slowly increasing slope, and no asymptotic
result is available for the quadrature channel. At high SNR, the inner rings are almost equispaced, at a distance of
about $1.3$, and their masses grow almost linearly with the radius, as for a discretization of the uniform
distribution on the disc. The continuation stops after $\hat R_{34}$, since the margins of the KKT conditions near the
origin reach the accuracy with which $g$ is evaluated in double precision: the derivative of $G_0$ at the appearances
decreases from $0.98$ at $\bar R_1$ to $6\cdot10^{-8}$ at $\hat R_{33}$, and $g''(0)$ from $-0.26$ to
$-9\cdot10^{-10}$. The optimal input of the quadrature channel at high SNR, and its comparison with standard ring
constellations, are the subject of a companion paper.
\section{Conclusions}\label{sec:conclusions}

We have shown, for the scalar and the quadrature Gaussian channels with a peak constraint, that the support of the
capacity-achieving input can change only at the origin, that its radii and masses are real-analytic between
transitions, and that the capacity is continuously differentiable at every amplitude. At every forward transversal
transition, which includes all the transitions of the scalar
channel~\cite{g_fan_zou_gao_wang_2026_support_transitions_counting_law} and all the certified ones, the transition is
of the second order, with an explicit normal form and an explicit positive jump of the second derivative of the
capacity. With a validated continuation of
the stationarity system, we have determined rigorously the optimal input of the scalar channel up to $A\approx6.979$
and of the quadrature channel up to $13.53$~dB, where the support changes at one transition at a time, alternately by
the appearance of a mass at the origin and by its opening into a pair or a ring; floating-point continuations indicate that the same pattern persists at least
up to $A\approx17.92$ and $25.8$~dB, with margins that decrease quickly from one transition to the next, and we have
certified the $29$ further transitions of the quadrature channel up to $25.83$~dB one by one, each forward
transversal. We have also
shown that the conditions of~\cite{g_sharma_shamai_2010_transition_points} give the correct second transition of the
scalar channel when they are solved accurately.

Two questions remain open for the quadrature channel: whether every transition is forward, as in all our
computations, at the $34$ certified transitions up to $25.83$~dB, and as proved for the scalar channel
in~\cite{g_fan_zou_gao_wang_2026_support_transitions_counting_law}, which would in particular imply that the number of
nonzero rings is nondecreasing in the peak radius, and the asymptotic growth of the number of rings.
The validated continuation applies to other peak-limited channels, such as optical intensity channels, although
their different symmetry and boundary do not allow the localization at the origin to be carried over directly, and
the normal forms are useful, for example, to initialize numerical optimizations of input distributions close to a
transition.

\appendices
\section{Proofs of Section~\ref{sec:theory}}\label{app:proofs}

\emph{Notation.} For a probability measure $Q$ on the ball $\{|x|\le B\}$ of $\R^d$, the output density satisfies
$\varphi_d(|y|+B)\le f_Q(y)\le\varphi_d\big((|y|-B)^+\big)\le(2\pi)^{-d/2}$, where we write $\varphi_d(t)$ for the
value of $\varphi_d$ at any point of norm $t$. With the posterior mean $m_Q$ and covariance $V_Q$, we have $|m_Q|\le
B$, $0\preceq V_Q\preceq B^2\mathbb I_d$, and
\begin{equation}
\nabla i(x)=x-\E[m_Q(x+Z)]\,,\qquad\nabla^2i(x)=\mathbb I_d-\E[V_Q(x+Z)]\,,
\label{eq:app_dg}
\end{equation}
while, moving the derivatives from $x$ to the Gaussian weight, $\partial^\alpha\nabla^2i(x)=\allowbreak-\int V_Q(x+t)\,
(-\partial)^\alpha\varphi_d(t)\,\mathrm{d}t$ for every multi-index $\alpha$ with $|\alpha|\ge1$, which is bounded by a constant that depends only on
$B$ and $\alpha$.

\begin{lemma}\label{lem:app_cont}
Let $Q_k\to Q$ weakly on $\{|x|\le B\}$. Then $I(Q_k)\to I(Q)$, and $i(\cdot;Q_k)\to i(\cdot;Q)$ with all its
derivatives, uniformly on compact sets.
\end{lemma}

\begin{proof}
By the bounds on $f_Q$, the functions $|f_Q\log f_Q|$ and $\varphi_d(t)|\log f_Q(x+t)|$, for $x$ in a compact set,
are dominated by integrable functions that do not depend on $Q$, and the pointwise convergence $f_{Q_k}\to f_Q$ gives $I(Q_k)\to
I(Q)$ and $i(x;Q_k)\to i(x;Q)$. For the derivatives, we use~\eqref{eq:app_dg}: $m_Q$ and $V_Q$ are ratios of integrals
of bounded continuous functions, whose denominators stay away from zero on compact sets, so that they converge
pointwise, and they are bounded by $B$ and $B^2$ for every $Q$. Therefore, each derivative of $i$ converges pointwise,
while the derivative of the next order is bounded independently of $Q$, and the Arzel\`a-Ascoli theorem makes the
convergence uniform on compact sets.
\end{proof}

\begin{proof}[Proof of Lemma~\ref{lem:local}]
Take $A_k\to A^*$. When $A_k<A^*$, the scaled input $(A_k/A^*)X$, $X\sim P_{A^*}$, is admissible at $A_k$ and tends
weakly to $P_{A^*}$, so that $\liminf C(A_k)\ge C(A^*)$ by Lemma~\ref{lem:app_cont}, while $C(A_k)\le C(A^*)$. When
$A_k\ge A^*$, every subsequence of $P_{A_k}$ has, by compactness, a further subsequence with a weak limit $P^*$, which
is supported on the ball of radius $A^*$, and $C(A^*)\le C(A_k)=I(P_{A_k})\to I(P^*)\le C(A^*)$. In both cases,
$C(A_k)\to C(A^*)$, and every weak limit point of $P_{A_k}$ achieves $C(A^*)$, so that it is $P_{A^*}$ by (F1). Hence,
$P_{A_k}\to P_{A^*}$, and, by Lemma~\ref{lem:app_cont}, $g_{A_k}\to g_{A^*}$ with all its derivatives, uniformly on
compact sets.

For the local structure, we fix $\varepsilon$. Outside the $\varepsilon$-neighborhood of $Z_{A^*}$, $g_{A^*}$ is below a
negative constant, and so is $g_A$ for $A$ near $A^*$, so that the support radii of $P_A$, where $g_A=0$, are within
$\varepsilon$ of $Z_{A^*}$, which gives (i). If $s$ is a support radius of $P_{A^*}$, the portmanteau theorem gives
$\liminf P_A(\{||X|-s|<\varepsilon\})\ge P_{A^*}(\{|X|=s\})>0$, which gives (ii). If $g_{A^*}'(A^*)>0$, then $g_A'>0$ on
a neighborhood of $A^*$, where $g_A$ increases and vanishes only at $A$, which gives (iii). If $g_{A^*}''(z)<0$, then
$g_A''<0$ near $z$, where $g_A\le0$ is strictly concave and reaches $0$ at most once, which gives (iv).

For (v), we extend the radial profile to $r<0$ as an even function, and we take $\varepsilon$ with
$g_{A^*}''''<0$ on $[-2\varepsilon,2\varepsilon]$. Since $g_{A^*}''$ and $g_{A^*}'''$ vanish at $0$, $g_{A^*}''$ is
negative at $\pm\varepsilon$, and, for $A$ near $A^*$, these strict inequalities persist: $g_A''''<0$ on
$[-\varepsilon,\varepsilon]$ and $g_A''(\pm\varepsilon)<0$. The even function $g_A''$ is then strictly concave on
$[-\varepsilon,\varepsilon]$, with its maximum at $0$, and two cases arise. If $g_A''(0)\le0$, then $g_A''<0$ on
$(-\varepsilon,\varepsilon)$ except possibly at $0$, so that $g_A$ is strictly concave there, and, being even and
nonpositive, it can vanish only at $0$. If $g_A''(0)>0$, then $g_A''$ vanishes exactly at two points $\pm c$, and $g_A'$,
which is zero at $0$, is positive on $(0,c]$ and decreasing on $[c,\varepsilon)$, so that it has at most one zero
$b>c$. The origin is then a strict local minimum of $g_A\le0$, hence not a zero, and $b$ is the only possible support
radius in $(0,\varepsilon)$.
\end{proof}

\emph{The kernel.} If $X$ is uniform on the sphere of squared radius $u$, then $|X+Z|^2$ has the noncentral chi-square
density with $d$ degrees of freedom and noncentrality $u$,
\begin{equation*}
\Lambda_d(u,s)=\frac12e^{-(u+s)/2}\Big(\frac s2\Big)^{d/2-1}\sum_{k\ge0}\gamma_k\,u^ks^k\,,
\end{equation*}
with $\gamma_k=1/(4^kk!\,\Gamma(k+\frac d2))$,
i.e., $e^{-(u+s)/2}\cosh(\sqrt{us})/\sqrt{2\pi s}$ for $d=1$ and $\frac12e^{-(u+s)/2}I_0(\sqrt{us})$ for $d=2$. Since
$\Lambda_d(u,s)\,s^{1-d/2}$ is symmetric in $(u,s)$, and $\Lambda_d(s,\cdot)$ is a density,
\begin{equation}
\int_0^\infty\Lambda_d(u,s)\,u^{d/2-1}\,\mathrm{d}u=s^{d/2-1}\,,
\label{eq:app_norm}
\end{equation}
which is the image of $\int\varphi_d(y-x)\,\mathrm{d}x=1$ in the squared radii. For $0\le u_1\le\dots\le u_m$ and
$0<s_1<\dots<s_m$, we denote by $\Lambda_d^*[u_i;s_j]$ the $m\times m$ matrix whose $(i,j)$ entry is
$\partial_u^{\,l_i}\Lambda_d(u_i,s_j)$, where $l_i$ is the number of indices $i'<i$ with $u_{i'}=u_i$, i.e., repeated
values of $u$ are replaced by successive derivatives. The classical results on extended total
positivity~\cite[Ch.~3, Sec.~1]{karlin_1968_total_positivity} are stated on open intervals, and the end point $u=0$
corresponds to the origin of the input space, where the transitions occur; we therefore prove the total positivity of
$\Lambda_d$ directly.

\begin{lemma}\label{lem:tp}
For every $m\ge1$, $0\le u_1\le\dots\le u_m$ and $0<s_1<\dots<s_m$, $\det\Lambda_d^*[u_i;s_j]>0$.
\end{lemma}

\begin{proof}
The positive factors $\frac12e^{-s_j/2}(s_j/2)^{d/2-1}$ multiply the columns. In the rows, by the Leibniz rule, the
derivatives of order $l$ of $e^{-u/2}h(u)$ are $e^{-u/2}$ times a combination of the derivatives of order up to $l$ of
$h$, with coefficient one on the derivative of order $l$, so that, by row operations within each group of equal
$u_i$, $\det\Lambda_d^*[u_i;s_j]$ is a positive multiple of $\det[\partial_u^{\,l_i}\Lambda_0(u_i,s_j)]$, with
$\Lambda_0(u,s)=\sum_k\gamma_ku^ks^k$. Since the series converges absolutely, together with its derivatives in $u$, the
Cauchy-Binet formula, in the form of the basic composition formula~\cite[Ch.~1, Sec.~2]{karlin_1968_total_positivity}
for a counting measure on the index $k$, gives
\ifonecol
\[
\det\big[\partial_u^{\,l_i}\Lambda_0(u_i,s_j)\big]
=\sum_{k_1<\dots<k_m}\gamma_{k_1}\cdots\gamma_{k_m}\,\det\big[\partial_u^{\,l_i}u_i^{k_n}\big]_{i,n}\,
\det\big[s_j^{k_n}\big]_{n,j}\,.
\]
\else
\begin{multline*}
\det\big[\partial_u^{\,l_i}\Lambda_0(u_i,s_j)\big]\\
=\sum_{k_1<\dots<k_m}\gamma_{k_1}\cdots\gamma_{k_m}\,\det\big[\partial_u^{\,l_i}u_i^{k_n}\big]_{i,n}\,
\det\big[s_j^{k_n}\big]_{n,j}\,.
\end{multline*}
\fi
The generalized Vandermonde determinants $\det[s_j^{k_n}]$ are positive for $0<s_1<\dots<s_m$, and so are the
confluent ones $\det[\partial_u^{\,l_i}u_i^{k_n}]$ for $0<u_1\le\dots\le u_m$, since $u^k=e^{k\log u}$ and $e^{xy}$ is
extended totally positive~\cite[Ch.~1, Sec.~2 and Ch.~3, Sec.~1]{karlin_1968_total_positivity}; hence, if $u_1>0$,
every term is positive. If $u_1=\dots=u_j=0<u_{j+1}$, the first $j$ rows have entries
$\partial_u^{\,l}u^{k}|_{u=0}=l!\,\delta_{kl}$, $l=0,\dots,j-1$, so that the only nonzero terms are those with
$k_n=n-1$ for $n\le j$, and each of them equals $\prod_{l<j}l!$ times a confluent generalized Vandermonde determinant in
the positive nodes $u_{j+1},\dots,u_m$, which is positive. Since the term with $k_n=n-1$ for all $n$ is present, the
sum is positive.
\end{proof}

\begin{lemma}\label{lem:count}
Let $\xi$ be measurable on $(0,\infty)$, with $|\xi(s)|\le c(1+s)$, and assume that $(0,\infty)$ is the union of
consecutive intervals $B_1<\dots<B_{N+1}$ such that $\xi$ has the sign $(-1)^i\epsilon$, $\epsilon\in\{\pm1\}$, on
$B_i$ and does not vanish almost everywhere on any of them. Then $G(u)=\int_0^\infty\Lambda_d(u,s)\,\xi(s)\,\mathrm{d}s$ is
analytic on a neighborhood of $[0,\infty)$ and has at most $N$ zeros in $[0,\infty)$, counted with multiplicity.
\end{lemma}

\begin{proof}
Let $\Phi_i(u)=\int_{B_i}\Lambda_d(u,s)\,|\xi(s)|\,\mathrm{d}s$, so that $G=\epsilon\sum_i(-1)^i\Phi_i$. Since $\Lambda_d(u,s)$ is
entire in $u$, with $|\partial_u^l\Lambda_d(u,s)|$ bounded on compact sets of $u$ by a constant times
$(1+s)^ls^{d/2-1}e^{-s/2+c'\sqrt s}$, which is integrable near $s=0$ also for $d=1$, the functions $\Phi_i$ are
analytic, and their derivatives are obtained under the integral. Assume that $G$ has $N+1$ zeros $0\le u_1\le\dots\le
u_{N+1}$, counted with multiplicity. Then the $(N+1)\times(N+1)$ matrix with entries $\partial_u^{\,l_n}\Phi_i(u_n)$ has
the nonzero vector $((-1)^i)_i$ in its kernel, hence a zero determinant. By the basic composition
formula~\cite[Ch.~1, Sec.~2]{karlin_1968_total_positivity}, this determinant equals
\begin{equation*}
\int_{B_1}\!\!\cdots\int_{B_{N+1}}\det\Lambda_d^*[u_n;s_i]\,\prod_i|\xi(s_i)|\,\mathrm{d}s_1\cdots \mathrm{d}s_{N+1}\,,
\end{equation*}
where $s_1<\dots<s_{N+1}$ since the intervals are ordered, and it is positive by Lemma~\ref{lem:tp}, since $|\xi|$
does not vanish almost everywhere on any $B_i$. This contradiction proves the lemma.
\end{proof}

\begin{proof}[Proof of Theorem~\ref{thm:zeros}]
By~\eqref{eq:app_dg}, $g_A'(A)=A-\E[e\cdot m(Ae+Z)]$, where $m$ is the posterior mean of $X\sim P_A$ and $e$ a unit
vector. Given any output, the posterior of $X$ has the support of $P_A$, which contains the whole sphere of radius $A$,
so that $e\cdot m<A$, and $g_A'(A)>0$.

Let $\mu$ be the law of $|X|^2$ and $c_d=\pi^{d/2}/\Gamma(d/2)$, so that the Lebesgue measure of $\R^d$ is mapped by
$x\mapsto|x|^2$ to $c_du^{d/2-1}\,\mathrm{d}u$. The density of $|Y|^2$ is $f_S(s)=\int\Lambda_d(u,s)\,\mathrm{d}\mu(u)=c_ds^{d/2-1}f(\sqrt
s)$, where $f(\rho)$ is the radial profile of the output density. With $\kappa=e^{-C(A)-h(Z)}$, we have
$g(x)=\E[\log(\kappa/f(|x+Z|))]$, i.e., as a function of $u=|x|^2$,
\begin{equation*}
g(u)=\int_0^\infty\Lambda_d(u,s)\,\xi(s)\,\mathrm{d}s\,,\qquad\xi(s)=\log\frac{\kappa}{f(\sqrt s)}\,,
\end{equation*}
where $|\xi(s)|\le c(1+s)$, since $\varphi_d(\sqrt s+A)\le f(\sqrt s)\le(2\pi)^{-d/2}$.

\emph{Sign changes of $\xi$.} By~\eqref{eq:app_norm}, $f_S(s)-\kappa c_ds^{d/2-1}=\int\Lambda_d(u,s)\,\mathrm{d}\nu(u)$, with
$\nu=\mu-\kappa c_du^{d/2-1}\,\mathrm{d}u$ on $[0,\infty)$, and $\xi$ has the sign opposite to that of $f_S(s)-\kappa
c_ds^{d/2-1}$. If $P_A$ has $n$ inner spheres, and $\epsilon_0=1$ if the origin is a support point and $\epsilon_0=0$
otherwise, $\nu$ is positive at the $n+1+\epsilon_0$ atoms of $\mu$ and negative between them and above $A^2$, so that
it has $2n+2+\epsilon_0$ sign changes. We write
$\mathrm{d}\nu=h\,\mathrm{d}\sigma$, with $\sigma=\mu+u^{d/2-1}\,\mathrm{d}u$ and $h$ equal to $1$ at the atoms of $\mu$ and to $-\kappa c_d$
elsewhere. By Lemma~\ref{lem:tp} with distinct $u_i$, $\Lambda_d$ is totally positive on $[0,\infty)\times(0,\infty)$,
so that, by the variation-diminishing property~\cite[Ch.~5, Thm.~3.1(i)]{karlin_1968_total_positivity}, which holds on
any ordered set, $f_S-\kappa c_ds^{d/2-1}$ has at most $2n+2+\epsilon_0$ sign changes, and so does $\xi$. The measure
$\nu$ has infinite total variation, but the theorem requires only a $\sigma$-finite measure $\sigma$ and the absolute
convergence of the integral for every $s>0$, which holds, since $\int\Lambda_d(u,s)\,|h(u)|\,\mathrm{d}\sigma(u)=f_S(s)+\kappa
c_ds^{d/2-1}$ by~\eqref{eq:app_norm}. By Lemma~\ref{lem:count}, $g$ has at most $2n+2+\epsilon_0$ zeros in
$[0,\infty)$, counted with multiplicity.

\emph{Zeros forced by the support.} On the other hand, $g\le0$ on $[0,A^2]$, and the multiplicities of the zeros in
$(0,A^2)$ are the same in $r$ and in $u$. Each inner support radius $r_k$ is an interior maximum of $g$ with value $0$,
hence a zero of even multiplicity, at least $2$, and at least $4$ if $g''(r_k)=0$, since $g''(r_k)=4r_k^2\,d^2g/du^2$
where $g'(r_k)=0$. Every other zero in $(0,A^2)$ has even multiplicity, at least $2$, $A^2$ is a zero, and the origin is
a zero of multiplicity at least one if it is a support point or $g(0)=0$. The support radii alone account for
$2n+1+\epsilon_0$ zeros: two for each inner radius, one for $A^2$, and $\epsilon_0$ for the origin. This leaves at
most one. Hence:
\begin{itemize}
\item[(a)] there is no other zero in $(0,A^2)$, which would add at least two;
\item[(b)] $g''(r_k)<0$ at every inner support radius, since $g''(r_k)=0$ would add two;
\item[(c)] if $g(0)=0$ and the origin is not a support point, the origin is a zero of multiplicity one, so that
$dg/du=g''(0)/2<0$ there;
\item[(d)] if the origin is a support point with $g''(0)=0$, then $dg/du=0$ at $u=0$ and the origin is a zero of
multiplicity two, so that $d^2g/du^2=g^{(4)}(0)/12<0$ there.
\end{itemize}
\end{proof}

\begin{lemma}\label{lem:ext}
Let $(\theta^*,A^*)$ be a real parameter point of one of the families of Section~\ref{sec:theory} (the inputs
$P_\theta$, possibly with a mass $p_0$ at the origin of either sign, or with the mass at the origin replaced by a
sphere of squared radius $u$ of either sign), with $A^*>0$, $w^*>0$, inner radii in $[0,A^*)$ and a positive output
density. Then $\Phi$ is real analytic near $(\theta^*,A^*)$, and its derivatives of every order can be computed under
the integral.
\end{lemma}

\begin{proof}
Let $F_d(z)={}_0F_1(;\frac d2;z)$, which is entire. By~\eqref{eq:er}, the output density is
$f(\rho)=(2\pi)^{-d/2}\sum_jq_j\,e^{-(\rho^2+s_j)/2}\allowbreak F_d(s_j\rho^2/4)$, where the $q_j$ are the masses and the $s_j$ the
squared radii, the outer sphere having $s=A^2$ and mass $w$. Every term of $f$ is entire in the parameters for every
$\rho$, and, for complex $s$, $|F_d(s\rho^2/4)|\le F_d(|s|\rho^2/4)\le c\,e^{\sqrt{|s|}\rho}$.

We first construct a holomorphic logarithm of $f$ on a complex neighborhood $U$ of $(\theta^*,A^*)$. We write $f=w\,e_A\,
(1+\eta)$, where $\eta$ is the sum of the other terms divided by $w\,e_A$. Uniformly for $A$ in a small complex
neighborhood of $A^*$, which lies in a closed sector $|\arg A|\le\pi/4$ where the asymptotic expansion of the Bessel
functions is uniform, $F_d(A^2\rho^2/4)=\Gamma(\frac d2)(4\pi)^{-1/2}(A\rho/2)^{(1-d)/2}e^{A\rho}(1+O(1/\rho))$ as
$\rho\to\infty$, so that $|w\,e_A|$ is at least a constant times $\rho^{(1-d)/2}e^{-\rho^2/2+\mathrm{Re}(A)\rho}$ for
large $\rho$, while the other terms are at most constants times $e^{-\rho^2/2+\sqrt{|s_j|}\rho}$. Since the inner radii
are smaller than $A^*$, we can choose $U$ such that $\sqrt{|s_j|}\le\mathrm{Re}(A)-2\gamma$ on $U$ for some $\gamma>0$,
so that $|\eta|$ is at most a constant times $e^{-\gamma\rho}$, and $|\eta|\le\frac12$ for $\rho\ge\rho_0$. For
$\rho\ge\rho_0$, we set $L=\log w+\log e_A+\log(1+\eta)$, with $\log e_A=-\frac d2\log(2\pi)-(\rho^2+A^2)/2+\log
F_d(A^2\rho^2/4)$, where $\log F_d$ is the branch that is real for real $A$, and $\log w$ and $\log(1+\eta)$ are
principal logarithms; $L$ is holomorphic on $U$, and $e^L=f$. On the compact interval $[0,\rho_0]$, the density at
$(\theta^*,A^*)$ is bounded from below by a positive constant and $f$ is continuous, so that, shrinking $U$,
$\mathrm{Re}f>0$ there, and we take as $L$ the principal logarithm of $f$. At real parameters, $L=\log f$. We split the integral at $\rho_0$ and use the respective parameter-holomorphic logarithm on each part; agreement at
the splitting point is not needed.

On a polydisc $K$ compactly contained in $U$, every term of $f$ is bounded by a constant times $e^{-\rho^2/2+c\rho}$,
and $|L|\le c'(1+\rho^2)$, since $|\log(1+\eta)|\le2|\eta|$ and $|\log F_d(A^2\rho^2/4)|\le c''(1+\rho)$ for
$\rho\ge\rho_0$. Hence, the integrand $f\,L\,|S^{d-1}|\rho^{d-1}$, with $|S^{d-1}|$ the area of the unit sphere ($|S^0|=2$), is
holomorphic in the parameters for every $\rho$ and bounded on $K$ by an integrable function of $\rho$, and, by the
Cauchy estimates on a slightly larger polydisc, so are its derivatives of every order. By dominated convergence,
$\int_0^\infty f\,L\,|S^{d-1}|\rho^{d-1}\,\mathrm{d}\rho$ is holomorphic on $K$, and its derivatives are the integrals of the
derivatives of the integrand. At real parameters, it equals $\int f\log f\,\mathrm{d}y=-\Phi-h(Z)$, which proves the lemma.
\end{proof}

\begin{proof}[Proof of Theorem~\ref{thm:normal}]
(a) We extend $\Phi$ by the variable $p_0$ in a neighborhood of $0$, negative values included, which is possible by
Lemma~\ref{lem:ext}, and we denote by $\vartheta=(\theta,p_0)$ the extended unknowns. At $(\theta_{\bar A},0,\bar
A)$, the gradient in $\vartheta$ vanishes, since $\nabla_\theta\Phi=0$ at the CAID and $\partial_{p_0}\Phi=i(0)-i(\bar
A)=G_0(\bar A)=0$, and the Hessian $N$ in $\vartheta$ is $-\Gamma+D\prec0$ by Lemmas~\ref{lem:hess}
and~\ref{lem:indep}, with $\Gamma$ extended by the direction $v_{p_0}$ and $T=0$, as in the proof of
Theorem~\ref{thm:nondeg}. The implicit function theorem gives an analytic branch $\vartheta(A)=(\theta(A),p_0(A))$ of
zeros of $\nabla_\vartheta\Phi(\cdot,A)$, with $p_0(\bar A)=0$. Differentiating $\nabla_\vartheta\Phi(\vartheta(A),A)=0$
at $\bar A$ gives $N\vartheta'+\beta=0$, with $\beta=\partial_A\nabla_\vartheta\Phi$, and, eliminating $\theta'$,
\begin{equation*}
S\,p_0'(\bar A)=-\big(\beta_0-N_{0\theta}N_{\theta\theta}^{-1}\beta_\theta\big)\,,
\end{equation*}
where $S=N_{00}-N_{0\theta}N_{\theta\theta}^{-1}N_{\theta0}$ is the Schur complement of $N$ on $p_0$. The branch
$\theta_{\rm old}(A)$ of Theorem~\ref{thm:nondeg}, without the mass at the origin, satisfies
$N_{\theta\theta}\theta_{\rm old}'(\bar A)+\beta_\theta=0$, so that the right-hand side is minus the derivative at
$\bar A$ of $\partial_{p_0}\Phi(\theta_{\rm old}(A),0,A)=G_0(A)$, i.e., $S\,p_0'(\bar A)=-G_0'(\bar A)$. Moreover,
$-S=\sigma_0$ is the Schur complement of the positive definite matrix $\Gamma-D$ on the direction $v_{p_0}$, which is
positive and, since $D$ vanishes on $p_0$, at most its diagonal entry $\Gamma_{00}$. Hence, $p_0'(\bar A)=G_0'(\bar
A)/\sigma_0>0$, which gives~\eqref{eq:m0}.

For $A>\bar A$ close to $\bar A$, $p_0(A)>0$, and the other masses and the radii are close to those of $P_{\bar A}$, so
that the input of the branch is admissible. It satisfies the KKT equalities on its support by construction, and,
since its parameters converge to those of $P_{\bar A}$, its KKT function converges to $g_{\bar A}$ in $C^2$ on compact
sets by Lemma~\ref{lem:app_cont}. By Theorem~\ref{thm:zeros}, the zeros of $g_{\bar A}$ in $[0,\bar A]$ are the
support radii and the origin, all with $g''_{\bar A}<0$ except $\bar A$, where $g_{\bar A}'>0$. Away from small
neighborhoods of these zeros, $g_{\bar A}$ is negative and bounded away from zero, and so is the KKT function of the
branch, for $A$ close to $\bar A$. Near each zero other than $\bar A$, as in the proof of Lemma~\ref{lem:local}, the
KKT function of the branch is strictly concave and vanishes with zero derivative at the corresponding support point
(at the origin, by evenness), so that it is $\le0$ there, and near $A$ it is increasing and vanishes at $A$. Hence, it
is $\le0$ on $[0,A]$, and, by (F2) and (F1), the input of the branch is $P_A$.

For $A<\bar A$ close to $\bar A$, the same argument applies to the input of the restricted branch $\theta_{\rm
old}(A)$, without a mass at the origin, except at the origin, which is not in its support. There, its KKT function
takes the value $G_0(A)<0$, since $G_0(\bar A)=0$ and $G_0'(\bar A)>0$; it has zero derivative, by evenness, and it is
strictly concave on a fixed neighborhood of the origin, since $g''_{\bar A}(0)<0$. Hence, it is negative on that
neighborhood, the input of the restricted branch is $P_A$, and $P_A$ has no mass at the origin for $A\in(\bar
A-\delta,\bar A]$.

(b) We replace the mass at the origin by a sphere of squared radius $u$ with the same mass $p_0$. The sphere mean of
$\varphi_d(y-\cdot)$ on the sphere of radius $\sqrt u$ is
\begin{equation*}
e_{\sqrt u}=\sum_{k\ge0}\frac{(u/4)^k\,\Delta^k\varphi_d}{k!\,(d/2)_k}\,,
\end{equation*}
which is entire in $u$, and the mutual information $\Phi_s(\eta,p_0,u,A)$, where $\eta$ collects the other
parameters, is analytic near $(\eta_{\bar A},\bar p_0,0,\bar A)$ by Lemma~\ref{lem:ext}, negative $u$ included. For
$u>0$, $\partial_ue_{\sqrt u}=\partial_re_r/(2r)$ at $r=\sqrt u$, so that $\partial_u\Phi_s=p_0\,i'(\sqrt u)/(2\sqrt
u)=\frac{p_0}2\psi(\sqrt u)$. At $u=0$, $\partial_ue_{\sqrt u}=v_u=\Delta\varphi_d/(2d)$, and, since the Laplacian of a
radial function at the origin is $d$ times its second radial derivative, $-\int v_u\log f\,\mathrm{d}y=\Delta i(0)/(2d)=
\frac12g''(0)$, so that $\partial_u\Phi_s=\frac{p_0}2H$. The second derivative of the density in $u$ at $u=0$ is
$p_0\Delta^2\varphi_d/(4d(d+2))$, and $-\int\Delta^2\varphi_d\log f\,\mathrm{d}y=\Delta^2i(0)=\frac{d(d+2)}3g^{(4)}(0)$, since
$\Delta^2r^4=8d(d+2)$, so that this term contributes $D_u=\frac{p_0}{12}g^{(4)}(0)<0$ by Theorem~\ref{thm:zeros}. The
only other new second derivative of the density, $\partial_{p_0}\partial_uf=v_u$, contributes $\frac12H(\bar A)=0$.
Hence, the Hessian in $(\eta,p_0,u)$ at $(\eta_{\bar A},\bar p_0,0,\bar A)$ is $-\Gamma+\mathrm{diag}(D,D_u)\prec0$,
with $\Gamma$ extended by the direction $p_0v_u$, by Lemma~\ref{lem:indep}, and the implicit function theorem gives an
analytic branch with $u(\bar A)=0$. Eliminating the other unknowns from $\frac2{p_0}\partial_u\Phi_s=0$, which reduces
to $H=0$ at $u=0$, gives $\frac2{\bar p_0}S_u\,u'(\bar A)=-H'(\bar A)$, with $S_u$ the Schur complement on $u$, and
$\sigma_u=-\frac2{\bar p_0}S_u=-\frac{g^{(4)}(0)}6+\frac2{\bar p_0}\Gamma'_u$, where $\Gamma'_u\in(0,\Gamma_{uu}]$ is the
Schur complement on $u$ of the positive definite matrix $\Gamma-\mathrm{diag}(D,0)$, and $\Gamma_{uu}=\bar
p_0^2\int v_u^2/f\,\mathrm{d}y$, which gives the bounds on $\sigma_u$ and~\eqref{eq:b}. For $A>\bar A$, $u>0$, and the input is
admissible. Near the origin, the function $G(s)=g(\sqrt s)$ is analytic, with $G'(s)=\frac12\psi(\sqrt s)$ and
$G''(s)=\psi'(r)/(4r)$ at $r=\sqrt s$, which tends to $g^{(4)}(0)/12<0$ as $s\to0$; hence, for $A$ close to $\bar A$,
$G$ is strictly concave on $[0,\varepsilon^2]$, and it vanishes with zero derivative at $s=u$, so that $g\le0$ on
$[0,\varepsilon]$. Elsewhere, the KKT inequality holds as in~(a). For $A<\bar A$, on the restricted branch through
$\theta_{\bar A}$, with $u=0$ and the mass at the origin, $G(0)=0$ and $G'(0)=\frac12\psi(0)=\frac12H(A)<0$, since
$H(\bar A)=0$ and $H'(\bar A)>0$, and $G$ is strictly concave on $[0,\varepsilon^2]$, so that $g<0$ on
$(0,\varepsilon]$; elsewhere, the KKT inequality holds as in~(a), so that this input is $P_A$.
\end{proof}

\begin{proof}[Proof of Theorem~\ref{thm:slope}]
For a rotation-invariant probability measure $Q$ on the unit ball, let $\mathcal J(A,Q)=I(AU;AU+Z)$ with $U\sim Q$, so
that $C(A)=\max_Q\mathcal J(A,Q)$, attained at the law $Q_A$ of $X/A$, $X\sim P_A$. Let $K=[A_-,A_+]\subset(0,\infty)$. For $A\in K$, the output density $f(y)=\int\varphi_d(y-Au)\,\mathrm{d}Q(u)$ satisfies
$\varphi_d(|y|+A_+)\le f(y)\le\varphi_d\big((|y|-A_+)^+\big)$, and, with $\zeta=(y-Au)\cdot u$,
\begin{gather*}
\partial_Af=\int\zeta\,\varphi_d(y-Au)\,\mathrm{d}Q(u)\,,\\
\partial_A^2f=\int(\zeta^2-|u|^2)\,\varphi_d(y-Au)\,\mathrm{d}Q(u)\,,
\end{gather*}
where $|\zeta|\le|y|+A_+$. Hence, $|\partial_Af|$ and $|\partial_A^2f|$ are at most $(1+(|y|+A_+)^2)\,
\varphi_d((|y|-A_+)^+)$, the Cauchy-Schwarz inequality gives $(\partial_Af)^2/f\le\int\zeta^2\varphi_d(y-Au)\,\mathrm{d}Q(u)\le
(|y|+A_+)^2\varphi_d((|y|-A_+)^+)$, and $|\log f|\le-\log\varphi_d(|y|+A_+)$. Since $\int\partial_Af\,\mathrm{d}y=0$,
\begin{gather*}
\partial_A\mathcal J=-\int\partial_Af\,\log f\,\mathrm{d}y\,,\\
\partial_A^2\mathcal J=-\int\partial_A^2f\,\log f\,\mathrm{d}y-\int\frac{(\partial_Af)^2}f\,\mathrm{d}y\,,
\end{gather*}
where differentiation under the integral is justified by dominated convergence, all the integrands being bounded by
$c\,(1+|y|)^4\varphi_d((|y|-A_+)^+)$, with $c$ depending only on $A_\pm$ and $d$. Hence, $|\partial_A^2\mathcal J|\le
c_2$ for $A\in K$, uniformly in $Q$. Moreover, for fixed $y$, $f$, $\partial_Af$ and $\partial^2_Af$ are integrals of
bounded continuous functions of $u$, hence continuous in $(A,Q)$, and, by dominated convergence again,
$\partial_A\mathcal J$ is continuous in $(A,Q)$. Writing $\partial_Af$ as above and exchanging the integrals, with
$\nabla i(x)=-\int(y-x)\varphi_d(y-x)\log f(y)\,\mathrm{d}y$, we obtain
\ifonecol
\[
\partial_A\mathcal J(A,Q)=\int u\cdot\nabla i(Au;P)\,\mathrm{d}Q(u)=\int|u|\,i'(A|u|;P)\,\mathrm{d}Q(u)\,,
\]
\else
\begin{multline*}
\partial_A\mathcal J(A,Q)=\int u\cdot\nabla i(Au;P)\,\mathrm{d}Q(u)\\
=\int|u|\,i'(A|u|;P)\,\mathrm{d}Q(u)\,,
\end{multline*}
\fi
where $P$ is the law of $AU$, $i'$ is the derivative of the radial profile, and the last equality holds since $i$ is
radial, so that $\nabla i(x)=i'(|x|)\,x/|x|$.

Then $C(A')\ge\mathcal J(A',Q_A)\ge C(A)+\partial_A\mathcal J(A,Q_A)(A'-A)-\frac{c_2}2(A'-A)^2$ and, in the
same way, $C(A)\ge C(A')+\partial_A\mathcal J(A',Q_{A'})(A-A')-\frac{c_2}2(A'-A)^2$. Since $Q_{A'}\to Q_A$ weakly by
Lemma~\ref{lem:local}, both difference quotients converge to $\partial_A\mathcal J(A,Q_A)$, which is continuous in
$A$~\cite{milgrom_segal_2002_envelope}. At $Q_A$, the inner support radii contribute nothing, since $i'=g'=0$ there,
and neither does the origin, so that $C'(A)=w_A\,i'(A)=w_A\,g_A'(A)$, and the expression of $g_A'(A)$ follows
from~\eqref{eq:app_dg}. Finally, for a fixed $Q$, the I-MMSE identity~\cite{guo_shamai_verdu_2005_immse},
$\frac{d}{d\,\mathrm{snr}}I(\sqrt{\mathrm{snr}}\,U;\sqrt{\mathrm{snr}}\,U+Z)=\frac12\mathrm{mmse}(U\,|\,\sqrt{\mathrm{snr}}\,U+Z)$
in nats for real Gaussian noise of unit variance per dimension, with $\mathrm{snr}=A^2$, gives $\partial_A\mathcal
J=A\,\mathrm{mmse}(U\,|\,Y)=\mathrm{mmse}(AU\,|\,Y)/A$.
\end{proof}
\section{Quantities and Inequalities Checked in a Step}\label{app:checks}

In this appendix, we list the quantities that a step of the continuation of the scalar channel encloses and the
inequalities that it checks, so that the code of the drivers can be reviewed against them; the changes for the
quadrature channel are listed at the end.

\emph{Integrals and tails.} Every quantity is an integral in $t$ of $\varphi_1(t)$ times a function of $y=x+t$ that
depends on the input through the offsets $O_j=x-x_j$: $i(x)$ in~\eqref{eq:i}, $g'(x)=\int\varphi_1(t)\sum_j\pi_j(y)
O_j\,\mathrm{d}t$, where $\pi_j(y)$ are the posterior probabilities of the mass points, and $g''$, $g'''$ and $g''''$
in~\eqref{eq:dg}, with $v_P$ computed from the posterior moments around the exact midpoint of $x$. The derivatives
with respect to the parameters, which form $J$, $\partial_\lambda F$ and the total derivatives in~\eqref{eq:mv}, are
integrals of the same kind, obtained by differentiating the integrands. The integrals are computed on $[-L,L]$, with
$L=\lceil\sqrt{2b\log2}\,\rceil+2$ at $b$ bits of precision, i.e., $L=13$ at $80$ bits, and the integral on $|t|>L$
is added as an error ball. With $Q(L)=\int_L^\infty\varphi_1$, the tail bounds are the following.
\begin{itemize}
\item For $i(x)$, since $0\le-\log f_P(y)\le\frac12\log(2\pi)+(|t|+2A)^2/2$ for $|x|\le A$, the tail is at most
$\log(2\pi)Q(L)+L\varphi_1(L)+Q(L)+4A\varphi_1(L)+4A^2Q(L)$.
\item For $g'(x)$, since $|\sum_j\pi_jO_j|\le2A$, it is at most $4AQ(L)$.
\item For $g''$, $g'''$ and $g''''$, since $0\le v_P\le A^2$, it is at most $2A^2Q(L)$, $2A^2\varphi_1(L)$ and
$2A^2L\varphi_1(L)$, respectively, from $\int_{|t|>L}|t|\varphi_1=2\varphi_1(L)$ and $\int_{|t|>L}|t^2-1|\varphi_1=
2L\varphi_1(L)$ for $L>1$.
\item For the derivative of $i(x)$ in a direction $(\dot x_j,\dot p_j)$ of the positions and masses, the
differentiated integrand divided by $\varphi_1(t)$ is bounded by $K_0+K_1(|t|+2A)$, with $K_1=\max_j|\dot x_j|$ and
$K_0=\sum_j|\dot p_j|M_j$, where $M_j=\min\{1/p_j,2e^{(A^2-x_j^2)/2}/w\}$ bounds $\varphi_1(y-x_j)/f_P(y)$, since
$f_P(y)\ge\frac w2(\varphi_1(y-A)+\varphi_1(y+A))$ and $\varphi_1(y-x_j)\le e^{(A^2-x_j^2)/2}(\varphi_1(y-A)+
\varphi_1(y+A))$ for $|x_j|\le A$ (the drivers use the smaller of the two masses at $\pm A$, which is $w/2$), so that
$K_0$ is finite also when the mass at the origin vanishes. The tails of the derivatives of $g'$ and $g''$ are
bounded in the same way through the posterior moments, with $|O_j|\le2A$.
\end{itemize}
The integrator of Arb returns an enclosure for any requested tolerance, which affects only its width (we use a
relative tolerance of $2^{-30}$ on parameter boxes). When it cannot enclose an integral, the result is replaced by
the whole real line, so that every subsequent sign test fails.

\emph{Conditions of a step.} A step on a ball $\Lambda$ succeeds only if all the following conditions hold, where
every inequality is strict, except $h\le0$ in the origin check of the quadrature channel, and is checked on the enclosures, i.e., for all the values in them:
\begin{itemize}
\item[(i)] every component of $\Kr(\Zb,\Lambda)$ in~\eqref{eq:krawczyk} lies in the interior of the corresponding
component of $\Zb$, and, on $\Kr(\Zb,\Lambda)$, the masses, including $w$, are positive and the support points are
ordered (on the first ball of a branch parametrized by the new mass or squared radius, the parameter vanishes at the
left end; on the first branch of each channel, the mass at the origin is enclosed by a monotone bracket and the claim
of the first ball is restricted to the amplitudes above the transition, as described after
Proposition~\ref{prop:cert});
\item[(ii)] a point Krawczyk test encloses the root at the right end of $\Lambda$, and the enclosure lies in $\Zb$
and in the box of the next step (or in the box of the Krawczyk test of the transition);
\item[(iii)] the local conditions of Section~\ref{sec:method}: $g'(A)>0$, used on $0<A-x<0.9\,g'_{\rm
low}(A)/\max(1,A^2-1)$, with $g'_{\rm low}$ the lower end of its enclosure; $g''<0$, enclosed by mean-value forms
with $g'''$, on an interval $[x_k-u_L,x_k+u_R]$ around every interior support point; near the origin,
\eqref{eq:origin} if it is a support point, else the Hermite argument on $[0,d]$, $d\ge x_1$, or the concavity at
$x_1$ and the branch-and-bound on $[0,x_1-u_L]$;
\item[(iv)] on the remaining intervals of $\tau$, the bound $G+A|g'|\rho+A^2M_2\rho^2/2$ of the branch-and-bound
of Section~\ref{sec:method} is negative, with $G$ the enclosure~\eqref{eq:mv} at the midpoint, or, when it is not and
$G<0$, the same bound with $M_2$ replaced by the positive part of an upper bound of $g''$ on the interval.
\end{itemize}
A conditional step also proves that the transition function is increasing along the branch on its box, uses the
sign that this implies up to the root, e.g., $g(0)\le0$ together with $g''<0$ on $[0,x_0]$ before an
appearance, and restricts its claim to the parameters up to the root. At a transition, the one-dimensional Krawczyk test on
the transition function must succeed on $\Lambda^*$, the transition function must have opposite signs at the ends of
$\Lambda^*$, the second condition of the transition must hold on $\Lambda^*$, i.e., $g''(0)<0$ at an appearance and
$g''''(0)<0$ at a splitting, and the $128$-bit enclosure must lie inside the $80$-bit one.

\emph{Quadrature channel.} The integrals are in $\rho=|y|$, of the form~\eqref{eq:iquad}, with the kernels written
with the scaled Bessel functions $e^{-z}I_k(z)$, $z=r\rho$, so that $e^{-(\rho^2+r^2)/2}I_k(r\rho)=e^{-(\rho-r)^2/2}
e^{-z}I_k(z)$ is computed without overflow or cancellation. They are computed on $[0,R+L]$, with
$L=\lceil\sqrt{2b\log2}\,\rceil+4$ at $b$ bits of precision, and the tail $\rho\ge R+L$ is bounded with polynomial
envelopes in $\rho$, valid for $\rho\ge r+L$, where $e^{-z}I_k(z)\le1$: for instance, the kernel of~\eqref{eq:iquad} and
its first derivative in $r$ are at most $\rho\,e^{-(\rho-r)^2/2}$ and $2\rho^2e^{-(\rho-r)^2/2}$. Since
$I_1(z)/I_0(z)\ge z/(1+\sqrt{1+z^2})$, $e^{-c^2/2}I_0(c\rho)$ increases in $c$ for $\rho\ge c+2$, so that $1\le
e^{-r_k^2/2}I_0(r_k\rho)\le e^{-R^2/2}I_0(R\rho)$ on the tail, $0\le\ell(\rho)\le R\rho-R^2/2$, and the drivers use
$|\ell(\rho)|\le R\rho+R^2/2+1$, increased by $\log(1/w)$ for three or more components. With $t=\rho-r\ge L$ and $\rho\le(1+R/L)\,t$, a polynomial envelope $\sum_ka_k\rho^k$ gives the
tail bound $\sum_ka_k(1+R/L)^kM_k(L)$, with $M_k(L)=\int_L^\infty t^ke^{-t^2/2}\,\mathrm{d}t$ in closed form. The derivatives of
the integrals in the parameters, used in $J_F$, in $\partial_\lambda F$ and in the mean-value forms of
Section~\ref{sec:methodquad}, have envelopes of the same kind, which are listed in the sources of the drivers. The conditions of a step are (i)--(iv) above, with those near the origin replaced by the conditions of
Section~\ref{sec:methodquad}: $h+\max(M,0)\,\delta^2/2<0$, or $h\le0$ and $M<0$, when the origin is a support point,
and $\psi'(r)/r<0$ on $[0,d]$, with $d>b$, when an inner ring of radius $b$ is close to it.

\emph{Signed balls.} A mass ball that starts at $0$, e.g., $p_0\in[0,\varepsilon]$ on the first ball of a branch,
reaches slightly below $0$ through the rounding of its radius. Nothing is claimed there, but the bounds must hold on
the whole ball, which the quadrature drivers check, for a mass $p_0\ge-\delta\ge-10^{-8}$ at the origin, nonnegative
inner masses $m_k$ and an outer mass $w$. With $E_c=e^{-c^2/2}I_0(c\rho)=e_c/e_0$, the mixture is $S=e^\ell=p_0+
\sum_km_kE_{r_k}+wE_R$, with the sum over the inner rings, and the drivers check $w_{\rm lo}e^{-R_{\rm hi}^2/2}>
\delta$, with $w_{\rm lo}$ and $R_{\rm hi}$ the ends of the enclosures of $w$ and $R$ on the box, so that $S\ge-\delta+
wE_R\ge-\delta+w_{\rm lo}e^{-R_{\rm hi}^2/2}>0$ for all $\rho$ throughout the box, since $E_R\ge e^{-R^2/2}$, with
$E_R$ increasing in $\rho$; on the tail, where $E_c\le E_a\le E_R$ and $E_R\ge1$ are checked,
$(w-\delta)E_R\le S\le(1+\delta)E_R$, so that $|\ell|$ gains $\log(1/(w_{\rm lo}-\delta))$, and $E_R/S$ and $wE_R/S$
in the envelopes of the derivatives are at most $1/(w_{\rm lo}-\delta)$ and $1+\delta/(w_{\rm lo}-\delta)$. A
negative inner mass $q\ge-10^{-8}$ of the two-ring input is handled likewise, with $S=E_R[(1-q)+qE_a/E_R]$ checked
positive at $\rho=0$, where $E_a/E_R$ is largest. On the window, $\log S$ and $1/S$ are evaluated in ball arithmetic
in the rigorous integration, which fails if a ball of $S$ contains $0$. In the runs, a signed ball occurs only on the
first ball of $(\bar R_3,\bar R_4]$, with $p_0\ge-4.5\cdot10^{-14}$.

\emph{Certified transitions.} For a transition of Section~\ref{sec:beyond}, the unknowns are $Z=(z,R)$, with $z$
the radii and masses of the branch before it, and $G=(F,E)=0$, where $F$ is~\eqref{eq:stat} with $i(r_k)-i(R)$ and
$g'(r_k)$, plus $i(0)-i(R)$ at an opening, and $E=i(0)-i(R)$ at an appearance, $E=g''(0)$ at an opening. Newton's
method gives a dyadic point $\tilde Z$. The forward differences $J^{\rm fd}_{ij}=(G_i(\tilde Z+he_j)-G_i(\tilde Z))/h$,
$h=2^{-k}$, are computed in ball arithmetic, so that their radii include the evaluation errors divided by $h$; $h$ is
close to $(2\varepsilon/B_2)^{1/2}$, which balances the two error terms, and the midpoints of $J^{\rm fd}$ give the
preconditioner $Y$. By the mean value theorem, each exact quotient is $\partial_jG_i$ at a point of $[\tilde Z,\tilde
Z+he_j]$, so that $J_{ij}(Z)\in J^{\rm fd}_{ij}\pm B_{2,i}(\sum_ld_l+h)$ on a box $\Zb$ centered at $\tilde Z$, with
$d_l=\max_{\Zb}|Z_l-\tilde Z_l|$ and $B_{2,i}$ a bound of the second derivatives of $G_i$ on $\Zb+[0,h]$.

The analytic bounds $B_{2,i}$, and $a_\theta$ below, come from the following lemma. With $\Lambda=\log S$,
$S=p_0+\sum_km_ke_{r_k}/e_0+we_R/e_0$, one has $i(x)=|x|^2/2-\E_x[\Lambda(|Y|)]$ up to a constant, $Y=x+W$,
$W\sim\mathcal N(0,\mathbb I_2)$, and $\partial_r^a\E_{re}[\phi(Y)]=\E_{re}[\phi(Y)He_a(e\cdot W)]$ for a unit vector
$e$, so that, by the Cauchy--Schwarz inequality and $\E[He_a^2]=a!$, $|\partial_r^a\partial_\theta
i(re)|\le\sqrt{a!}\,(\E_{re}[(\partial_\theta\Lambda(|Y|))^2])^{1/2}$ for $\theta$ a radius, a mass, or $R$. The
driver bounds $|\partial_\theta\Lambda(\rho)|$ by a polynomial $p_\theta(\rho)$ with nonnegative coefficients, e.g.,
$r_k+\rho$ for a radius and $1/m_k+1/w$ for a mass, from $I_1\le I_0$ and $m_ke_{r_k}\le Se_0$, for positive masses,
which it checks on each box; then $\E_x[p_\theta^2]\le\E[p_\theta(R+|W|)^2]$ for $|x|\le R$, a finite sum of moments
of $|W|$. The second derivatives are bounded in the same way.

The KKT function is checked as $g=i(r)-i(R)$ at $\tilde Z$, and carried to the root $Z^*\in K$: with
$a_\theta=(\E[p_\theta(R+|W|)^2])^{1/2}$ on the hull of $\tilde Z$ and $K$, $R$ its upper end, and
$s=\sum_\theta a_\theta\max_K|Z_\theta-\tilde Z_\theta|$, the derivatives of $i$ in $r$ move by at most $\delta_1=s$,
$\delta_2=\sqrt2\,s$, $\delta_4=\sqrt{24}\,s$ at every $|x|\le R$, and $g$ by at most
$\delta_0=2s+(|\tilde g'(\tilde R)|+s+M_2d_R)d_R$, with $d_R=\max_K|R-\tilde R|$ and $M_2\ge|g''|$. A certificate
requires: (i) $\Kr(\Zb)$ in the interior of $\Zb$, with positive masses and ordered radii on $K=\Kr(\Zb)$; (ii)
$\tilde g'(\tilde R)>\delta_1$ and $d_R<\delta_R=0.9(\tilde g'(\tilde R)-\delta_1)/M_2$, so that $g^*<0$ on $[R_{\rm
lo},R^*)$ for a dyadic $R_{\rm lo}\in(\tilde R-\delta_R,\tilde R-d_R)$; (iii) $\tilde g''+\delta_2<0$ on a fixed
interval around each $\tilde r_k$ that contains the interval of $r_k$ in $K$, where $g^*(r_k^*)=g^{*\prime}(r_k^*)=0$;
(iv) on $[0,a_0]$, $\tilde g''+\delta_2<0$ at an appearance, $\tilde g''''+\delta_4<0$ at an opening, so that
$g^*<0$ on $(0,a_0]$; (v) on the cells that cover the gaps between these fixed intervals, up to $R_{\rm lo}$, the
Taylor bound of $\tilde g$ plus $\delta_0$ negative, so that (ii)--(v) cover $[0,R^*]$ for every $Z^*\in K$; (vi)
$E'=\partial_RE+\nabla_zE\cdot\dot z>0$, with the blocks of the Jacobian enclosed on $K$ and $\dot z$ from $F_z\dot
z=-F_R$ by an approximate inverse with $\beta=\|\mathbb I-YF_z\|_\infty<1$ and the residual bound divided by
$1-\beta$.

At $\hat R_{34}$ ($16$ inner rings, $34$ unknowns, $192$ bits), after $13$ Newton iterations, the enclosures of $G(\tilde
Z)$ have radii at most $3.6\cdot10^{-49}$; with $h=2^{-91}$ and $B_2\le3.43\cdot10^6$, i.e., $B_2h\le1.384\cdot10^{-21}$,
the largest radius of the enclosure $J^{\rm fd}_{ij}\pm B_{2,i}(\sum_ld_l+h)$ of the Jacobian is at most
$3.136\cdot10^{-21}$; $K$ has radii at most $8.8\cdot10^{-42}$, with $R^*=27.675844614957168566946\ldots$,
$s\le5.9\cdot10^{-39}$ and $\delta_0\le1.2\cdot10^{-38}$; $\tilde
g''''+\delta_4\le-1.1\cdot10^{-8}$ on $[0,0.0234]$, $\delta_R=3.6\cdot10^{-4}$, the concavity intervals extend from
$0.047$ to $0.375$ on each side, $111$ cells cover the $17$ gaps with bounds at most $-1.39\cdot10^{-16}$,
$\beta\le5\cdot10^{-13}$, and $E'\in[1.307\cdot10^{-7}\pm4.4\cdot10^{-11}]$.

\bibliographystyle{IEEEtran}
\bibliography{refs}

\end{document}